\documentclass[]{pasj02}

\jyear{2026}
\Received{}
\Accepted{}

\newcommand{\Msun}{M_\odot}
\newcommand{\al}{\alpha\lambda}
\newcommand{\kms}{\mathrm{km\,s^{-1}}}

\begin{document}

\title{Formation of the \textit{Gaia} DR4 dormant black hole binaries: common-envelope efficiency, red-supergiant progenitors, and natal kicks}

\author{
 Tomoya \textsc{Kinugawa}\altaffilmark{1,2,3}\altemailmark \email{kinugawa@shinshu-u.ac.jp}\orcid{0000-0002-3033-4576}
}
\altaffiltext{1}{Faculty of Engineering, Shinshu University, 4-17-1, Wakasato, Nagano-shi, Nagano, 380-8553, Japan}
\altaffiltext{2}{Research Center for Advanced Air-mobility Systems, Shinshu University, 4-17-1, Wakasato, Nagano-shi, Nagano, 380-8553, Japan}
\altaffiltext{3}{Research Center for the Early Universe (RESCEU), School of Science, The University of Tokyo, Bunkyo, Tokyo 113-0033, Japan}


\maketitle

\begin{abstract}
Can low-mass companions eject the envelopes of black hole (BH) progenitors and retain wide orbits?
Of the 26 dormant BH candidates in \textit{Gaia} DR4, 23 have measured companion metallicities.
We reconstructed their possible common-envelope (CE) histories, including internal energy and all recombination energy.
With standard winds, only the two shortest-period binaries admit CE efficiencies $\alpha\leq1$.
Scaling each binary's winds by 0.4--1 raises this number to seven.
Near solar metallicity, roughly halving wind mass loss lets initially less massive stars form the observed BHs and enter a CE with thin envelopes.
For 18 binaries of near-solar metallicity with red-supergiant solutions and little post-collapse tidal evolution, we used M31's large red-supergiant sample at similar metallicity as a luminosity benchmark.
Without luminosity constraints, 12 require $\alpha>1$ under both delayed explosions and complete collapse.
Their median minimum efficiency is 1.7.
Weaker winds lower Gaia BH7's minimum CE efficiency from 32 to 4.8.
With no minimum CE-to-collapse interval, delayed explosions allow donors no brighter than M31's brightest confirmed red supergiant in seven systems.
Complete collapse permits fainter donors, raising this count to 15.
Requiring $\alpha\leq1$ in the same solution leaves four and five systems, respectively.
Mean eccentricity is 0.48 for the 17 of these 18 with periods exceeding 100 days.
For complete collapse from circular orbits, isotropic natal kicks of $30\,\mathrm{km\,s^{-1}}$ raise the predicted mean from 0.10 without kicks to 0.50.
Gaia BH22 requires at least $42\,\mathrm{km\,s^{-1}}$.
At $30\,\mathrm{km\,s^{-1}}$, both models use parameters maximising detections for complete collapse at each metallicity.
For 17 detections, the probability of measuring no BH below the observed minimum of $6.03\,M_\odot$ is $7\times10^{-7}$ for delayed explosions and 25\% for complete collapse.
Complete collapse eases mass and luminosity constraints but requires kicks for initially circular orbits.
Weaker winds substantially ease envelope ejection, yet most systems require $\alpha>1$.
\end{abstract}

\section{Introduction}\label{sec:intro}
The gravitational-wave transient catalogue GWTC-5.0 lists 390 compact binary coalescence candidates \citep{GWTC5}. The origins of merging binary BHs remain uncertain. Proposed origins include
isolated binaries at low metallicity (e.g., \cite{Belczynski2016}; \cite{Stevenson2017}; \cite{Giacobbo2018}), the remnants of Population III stars (e.g., \cite{Kinugawa2014}, \yearcite{Kinugawa2016}, \yearcite{Kinugawa2020}; \cite{Hartwig2016}; \cite{Tanikawa2021}),
dense star clusters (e.g., \cite{PortegiesZwart2000}; \cite{Rodriguez2016}), field triples (e.g., \cite{Silsbee2017}; \cite{Antonini2017}), the discs of active galactic nuclei (e.g., \cite{Bartos2017}; \cite{Stone2017}) and primordial BHs (e.g., \cite{Bird2016}; \cite{Sasaki2016}).
A merger keeps little of its formation history: different histories of wind mass loss, envelope ejection and natal kicks can lead to similar BH masses and spins.
Dormant BHs in \textit{Gaia} binaries keep more of it, in their present orbits, in companions whose surfaces record the metallicity of the progenitors, and in their paths through the Galaxy.

The wide orbits of dormant BHs with low-mass companions pose a problem for isolated binary evolution.
A massive star can expand far enough to engulf its companion. If a common envelope (CE) forms, a low-mass companion must release enough orbital energy to eject the envelope before the stars merge.
Mass loss and a natal kick at core collapse can change the semi-major axis and eccentricity of the orbit or disrupt the binary.
The BH mass and the surviving orbit pose two linked questions.
Which progenitors could eject their envelopes and leave a sufficiently wide binary, and what combinations of mass loss and kick could take that binary into the orbit observed today?

Gaia BH1 illustrates how to test the first step. Kotko, Banerjee, and Belczynski (\yearcite{Kotko2024}) obtained a BH1-like binary by ejecting the loosely bound envelope of a red supergiant with a low-mass companion.
At the onset of mass transfer, their donor had a mass of $17.2\,\Msun$ and an effective temperature of about 3550~K, and the orbital separation was about $3260\,R_\odot$.
For a donor filling its Roche lobe on this circular orbit, we estimate a radius of about $2000\,R_\odot$ and hence $\log(L/L_\odot)\simeq5.75$.
The example contains two requirements that pull against each other. A wide orbit survives most easily if the donor has swollen into a red supergiant whose envelope is loosely bound; but a BH as heavy as those observed needs a massive core, and a star with such a core is luminous.
Whether stars that luminous exist as red supergiants can be checked against observation, a point made for the progenitors of merging binary BHs by \citet{Klencki2021}.
We use M31 for the check, because its red supergiants have near-solar and higher metallicities, like the systems that are hardest to make, and a sample of 117 stars brighter than $\log(L/L_\odot)=5$ at a common distance is available, with the membership and photometry of the most luminous examined one by one.
There McDonald, Davies, and Beasor (\yearcite{McDonald2022}) find an empirical upper luminosity of $\log(L/L_\odot)=5.53\pm0.03$ for securely identified red supergiants, with one candidate of uncertain membership at $5.75\pm0.11$.
A rare progenitor could lie above the empirical limit. But the comparison gives the formation model a test that has nothing to do with the orbit:
among the donors that reproduce the BH mass and orbit, are there red supergiants with luminosities at or below the empirical limit?

\textit{Gaia} DR4 makes this comparison possible for individual binaries across a range of masses, periods and metallicities.
That \textit{Gaia} astrometry would reveal dormant BHs was predicted before the first \textit{Gaia} BH discovery \citep{Yamaguchi2018,Kinugawa2018,Shikauchi2022}; the predicted number of detections depends on how BH formation varies with metallicity and on the efficiency of CE ejection \citep{Kinugawa2018,Shikauchi2022}.
The discoveries came with Gaia BH1 \citep{ElBadry2023a}, Gaia BH2 \citep{Tanikawa2023,ElBadry2023b} and Gaia BH3 \citep{Panuzzo2024}, and already illustrated the difficulty of producing a wide orbit through a CE \citep{ElBadry2023a,ElBadry2023b}.
Of the 26 solid candidates reported by \citet{Mazeh2026}, 23 have companion metallicities available for our formation models.
Other proposed histories include a CE efficiency well above unity \citep{ElBadry2023b,Shikauchi2023,Mapelli2026}, isolated evolution in which the progenitor remains compact \citep{Gilkis2024,Kruckow2024,Iorio2024}, stable non-conservative mass transfer \citep{Olejak2025}, and assembly in a star cluster \citep{Shikauchi2020,Tanikawa2024,ElBadry2024,Nagarajan2025b,MarinPina2026a}.
We therefore test whether a progenitor could have avoided interaction before interpreting the present orbit in terms of a CE.

The orbit left by the interaction sets the initial conditions for BH formation.
If the orbit was circular immediately before collapse, sudden symmetric mass loss alone can produce eccentricity in the surviving binary. A natal kick changes the relative velocity as well, so the measured orbit constrains the two effects jointly.
For BH X-ray binaries the mass loss and kick have been inferred from the orbit and the Galactic motion together \citep{Willems2005,Gualandris2005,Fragos2009,Wong2012}, and kinematic estimates exist for larger samples \citep{Atri2019}, lately including Gaia BH1 and BH2 \citep{Nagarajan2024}; but the X-ray binaries have been reshaped by mass transfer and tides since the collapse.
VFTS~243 is a binary in the Large Magellanic Cloud containing a BH of at least $9\,\Msun$ and an O-type star \citep{Shenar2022}. Its nearly circular 10.4-d orbit has been used to constrain both the mass lost at collapse and the natal kick \citep{Banagiri2023,VignaGomez2024}. In short-period binaries with massive companions, however, tides and subsequent mass transfer can circularise an initially eccentric post-collapse orbit \citep{LopezOller2026}.
Wide \textit{Gaia} binaries extend this test to systems with substantial eccentricities, whose periods of months to years and low-mass companions mean that later tides or mass transfer have had little effect on the orbit left by the collapse.
We use the Galactic motions of the wide disc binaries to constrain a common centre-of-mass recoil speed.

The scarcity of low-mass BHs provides a further test of how wide binaries form.
In a larger sample of \textit{Gaia} binaries, \citet{Shui2026} infer a gap in the compact-object mass distribution from about 2.3 to $6.4\,\Msun$.
Natal kicks could deepen this gap in wide binaries by preferentially disrupting systems with light BHs \citep{Fishbach2025}.
\citet{Mapelli2026b} find that the predicted number of DR4 detections favours models with stronger kicks, while the mixture of kick prescriptions inferred from the detected systems alone is sensitive to metallicity and binary evolution.
Dynamical assembly can also contribute eccentric systems \citep{MarinPina2026}.

We ask what each binary requires of its progenitor and of the collapse that formed the BH. Taken system by system, the requirements can single out an ingredient that fails, such as a wind prescription, as well as test the channel as a whole.
We follow candidate CE histories through envelope ejection, wind mass loss and core collapse, apply the natal kick, and compare the resulting BH mass, period and eccentricity with the measurements for each binary, with a sampling built to resolve narrow regions of solutions in initial period.
We determine the smallest $\al$ found on our grid, where $\alpha$ is the CE efficiency and $\lambda$ describes the binding of the donor envelope.
For solutions with red-supergiant donors we ask whether the same track also satisfies the M31 luminosity constraint.
We also estimate how many low-mass BHs \textit{Gaia} would have detected in DR4 if the wide binaries formed through this red-supergiant path.
For the 21 long-period systems, we use the present orbits to constrain natal kicks and mass loss at collapse under different assumptions about the pre-collapse eccentricity. We exclude BH4 and BH17 from this test because tides may have altered their orbits since collapse.
We find that the dormant BHs connect two observations that are rarely compared with each other, the masses of BHs in wide binaries and the upper luminosity limit of red supergiants, and that they separate two problems that a single adjustable efficiency conflates, making the BH and keeping the orbit wide.

Section~\ref{sec:data} describes the data and section~\ref{sec:methods} the calculations. We present the results in section~\ref{sec:results}, discuss their implications in section~\ref{sec:discussion}, and summarise our conclusions in section~\ref{sec:conclusions}.

\section{Data}\label{sec:data}
\subsection{The DR4 sample}\label{sec:sample}
Our sample is the 26 dormant BH candidates that \citet{Mazeh2026} classify as ``solid'' in \textit{Gaia} DR4 (\cite{Prusti2016}, \yearcite{GaiaDR4}); we keep their numbering, BH1 to BH26. From their table~1, which we call the catalogue, we take the orbital period $P$, the eccentricity $e$, the masses of the two components and the metallicity [M/H] of the companion. We consider all 26 systems in the analysis of their Galactic motions, but restrict the calculations of binary evolution to the 23 with a measured companion metallicity.

The companions of BH6 and BH10 are hot subdwarfs and that of BH21 is a white dwarf.
The catalogue assumes masses for these stars and gives no metallicities.
All three companions have lost their envelopes, so we cannot use their present masses as initial masses in our calculations.
We convert [M/H] to the metal mass fraction with $Z = 0.02\times10^{[\mathrm{M/H}]}$ and cap it at $Z=0.03$, the upper limit of the stellar models; the cap affects BH14 and BH19, both with [M/H] $=+0.32$.

The catalogue gives no uncertainties for [M/H]. For 20 of the 23 systems its value is the one derived from the low-resolution BP/RP (XP) spectra of \textit{Gaia} in the archive \citep{Creevey2026}. In the validation of the release such metallicities exceed calibrated spectroscopic ones by 0.1~dex in the median, more so for metal-poor stars, with a scatter (median absolute deviation) of 0.14~dex \citep{Heiter2026}; the three systems with high-resolution spectroscopy are compared in the appendix. We use the catalogue values without correction. The one exception is BH15, for which the catalogue quotes [M/H] $=-1.29$ from Andrae, Rix, and Chandra (\yearcite{Andrae2023}), whereas their public table (version V2.1; \cite{AndraeTable}) lists $-1.22$ with the same effective temperature and surface gravity. We adopt the value of the table. Since the metallicity sets the wind mass loss, and so can be traded against the strength of the winds, we examine how the choice of metallicity scale changes the wind strengths required to reproduce the observed binaries (subsection~\ref{sec:wind}).

\subsection{Astrometry and radial velocities}
We compare the peculiar velocities perpendicular to the line of sight of all 26 systems with those of nearby stars and, for the systems with a systemic radial velocity, also determine the full space motion and the Galactic orbit.
For the kinematic analysis we take, for all 26 systems, the position, proper motion and orbital elements from the DR4 two-body orbit tables \citep{Arenou2026}, and the distance from the zero-point-corrected parallax of \citet{Mazeh2026}; for uniformity the DR4 values are also used for BH1--BH3.

The orbital solutions give a systemic radial velocity for eight systems (BH1--BH4, BH12, BH15, BH17 and BH26) and none for the other 18. For six of these 18 DR4 lists a radial velocity of the source: for BH8, BH16 and BH18 a systemic velocity derived for astrometric binaries directly from the RVS cross-correlation functions \citep{Bashi2026}, which we use as a check (subsection~\ref{sec:space}), and for BH11, BH22 and BH25 a radial velocity combined over the epochs, which for orbital semi-amplitudes of 36--$136\,\kms$ does not give the systemic velocity.
DR4 also publishes epoch radial velocities for sources brighter than $G_{\rm RVS}=14$, which include five of the 18 (BH8, BH14, BH16, BH18 and BH22); nearly all of their epochs are flagged as invalid by the pipeline \citep{Blomme2026}. We use the astrometric orbits to test whether these data nevertheless constrain the systemic velocities (subsection~\ref{sec:epochrv}). For BH16, BH18 and BH22 we also use the FEROS radial velocities reported by \citet{Mazeh2026}.

\section{Methods}\label{sec:methods}
We first ask which formation histories are possible for each binary given its BH mass and orbit. For the 21 long-period binaries we also test whether mass transfer was necessary.
A viable history for an individual binary may be rare. We therefore simulate a population of binaries that undergo a CE with a red supergiant and ask how often \textit{Gaia} would detect a sample like the one observed.
\subsection{Binary evolution model}\label{sec:code}
For each of the 23 binaries we search for CE histories that reproduce the observed BH mass, orbital period and eccentricity. We evolve candidate binaries with a modified version of BSEEMP (commit \texttt{a365982}), the extension of the BSE code \citep{Hurley2002} to massive and extremely metal-poor stars by \citet{Tanikawa2020}. To test each candidate, we impose the natal kick vector and the orbital phase at the collapse instead of drawing them at random (subsections~\ref{sec:kick} and \ref{sec:search}).

At the adopted metallicities only BH3, BH5 and BH15 lie in the range $2\times10^{-4}\le Z\le 2\times10^{-3}$, in which the code uses fitting formulae for metal-poor stars. For these three systems we compare two stellar models, L and M; model L assumes stronger convective overshooting than model M \citep{Tanikawa2021LM}. For the remaining 20 systems, which we call the near-solar sample, the code uses the standard formulae of BSE \citep{Hurley2000}, with which it does not evolve stars above $200\,\Msun$.
We include tides and wind accretion, let the companion accrete at most half of the mass transferred by stable Roche-lobe overflow, allow Hertzsprung-gap donors to enter a CE rather than merge with the companion, and omit pair instability.
When a donor in core helium burning loses its envelope in a CE, we let the helium star keep the fraction of this stage already completed \citep{Hurley2000}, whereas the public version, like the original BSE, reduces its age to about a tenth of the corresponding value.

In the main survey we multiply the wind mass-loss rates of all stars more luminous than $4000\,L_\odot$, in every regime, by the same factor $f_{\rm w}$, a parameter for testing the sensitivity to the winds rather than a physical wind model (subsection~\ref{sec:search}). With $f_{\rm w}=1$ the code uses its standard rates, which for luminous cool stars are those of Nieuwenhuijzen and de Jager (\yearcite{Nieuwenhuijzen1990}) scaled with $Z^{1/2}$. In separate tests we weaken the winds of one regime only: those of hydrogen-rich stars with $T_{\rm eff}<12500$~K, of hotter hydrogen-rich stars, or of helium stars (subsection~\ref{sec:wind}).

In the CE search we vary the wind strength for the delayed supernova model of \citet{Fryer2012} and for complete collapse. We also test their rapid model with standard winds. Under complete collapse, whenever the delayed model gives a baryonic remnant above $3\,\Msun$, the entire pre-collapse mass becomes the baryonic remnant. In all three prescriptions the gravitational BH mass is 0.9 times the baryonic remnant mass.

When the code treats the CE and the core collapse in the same step, as it does if the core left by the CE is already at the point of collapse, we assume that the envelope has been ejected before the core collapses. We therefore take the mass of the stripped core as the pre-collapse mass, as is the default in COSMIC \citep{Zevin2019,Breivik2020}, and keep the eccentricity that the mass loss and the kick produce, as for a collapse at any other time; the circular orbit left by the CE is then the pre-collapse orbit of subsection~\ref{sec:kick}. The public version of BSEEMP instead includes the envelope in the mass lost at such a collapse and resets the eccentricity to that of the orbit left by the CE. Whether the envelope can be ejected in time is discussed in subsection~\ref{sec:alpha}.

\subsection{Common-envelope evolution with constant $\lambda$}\label{sec:ce}
At the onset of the CE the donor has mass $M_{\rm d}$, core mass $M_{\rm c}$, envelope mass $M_{\rm env}=M_{\rm d}-M_{\rm c}$ and radius $R_{\rm d}$. For a companion of fixed mass $M_2$, the orbital separations before and after the ejection of the envelope, $a_{\rm i}$ and $a_{\rm f}$, satisfy the energy balance of the code \citep{Hurley2002}
\begin{equation}
\frac{G M_{\rm d}M_{\rm env}}{\lambda R_{\rm d}} = \alpha\left(\frac{G M_{\rm c}M_2}{2a_{\rm f}}-\frac{G M_{\rm c}M_2}{2a_{\rm i}}\right),
\label{eq:ce}
\end{equation}
where $\alpha$ is the CE efficiency and $\lambda$ describes the binding of the envelope. Both orbital-energy terms use $M_{\rm c}$.
At the onset of Roche-lobe overflow $R_{\rm d}=r_{\rm L}(q_{\rm d})\,a_{\rm i}$, where $q_{\rm d}=M_{\rm d}/M_2$ and $r_{\rm L}$ is the Roche-lobe radius of the donor in units of the separation \citep{Eggleton1983}. Thus
\begin{equation}
\al=\frac{2M_{\rm d}M_{\rm env}}{r_{\rm L}(q_{\rm d})\,M_{\rm c}M_2\,(a_{\rm i}/a_{\rm f}-1)} .
\label{eq:al}
\end{equation}
Since $\alpha$ and $\lambda$ enter only as their product, the orbit constrains $\al$ and not $\alpha$ alone. For a given binary at the onset of the CE, a wider orbit after the CE releases less orbital energy and therefore requires a larger $\al$.
We set $\lambda=1$ in the code, so that its efficiency parameter is $\al$, and quote $\al$ throughout. In subsection~\ref{sec:alpha} we estimate $\lambda$ for the donors of our solutions to infer $\alpha$.

\subsection{Mass loss and natal kicks at collapse}\label{sec:kick}
The post-collapse orbit constrains the separation at collapse independently of the natal kick. We use this constraint to select CE histories and to find the kicks compatible with each orbit \citep{Brandt1995,Kalogera1996}.

Let $a$ and $e$ be the semi-major axis and eccentricity immediately after collapse. We treat the collapse as instantaneous. The separation is then unchanged across the collapse and must lie between the periastron and apastron distances of the new orbit. If the pre-collapse orbit is circular, its radius $a_{\rm pre}$ therefore satisfies
\begin{equation}
a(1-e)\le a_{\rm pre}\le a(1+e).
\label{eq:kicksep}
\end{equation}
The winds of the stripped star can widen the orbit from $a_{\rm f}$ to $a_{\rm pre}$ before the collapse, which the survey follows (subsection~\ref{sec:search}); if the core collapses immediately after the envelope is ejected, $a_{\rm pre}=a_{\rm f}$.

Our CE models leave circular orbits by construction. In wide binaries later tides are too weak to ensure circularity, so we also test for a residual eccentricity below. To infer kicks we identify the post-collapse orbit with the present orbit for 21 of the 23 modelled systems. Tides may have altered the orbits of BH4 (1.9~d) and BH17 (21.6~d); we retain both in the evolutionary survey (subsection~\ref{sec:search}).

Let $M_{\rm pre}$ be the mass of the primary just before the collapse and $\Delta M=M_{\rm pre}-M_{\rm BH}$ the decrease in gravitating mass. The binary then has total mass $M'=M_{\rm BH}+M_2$. At a given $a_{\rm pre}$, the energy and angular momentum of the new orbit fix the relative speed $v'$ and its transverse component $v'_{\rm t}$,
\[
v'^2=G M'\left(\frac{2}{a_{\rm pre}}-\frac{1}{a}\right),
\qquad
v'_{\rm t}=\frac{\sqrt{G M'a(1-e^2)}}{a_{\rm pre}}.
\]
Let $\boldsymbol{v}_{\rm orb}$ be the pre-collapse velocity of the primary relative to the companion and $\psi$ its angle to the transverse component of $\boldsymbol{v}'$. The BH receives a kick
\begin{eqnarray}
\boldsymbol{v}_{\rm k}&=&\boldsymbol{v}'-\boldsymbol{v}_{\rm orb},\\
v_{\rm k}^2&=&v'^2+v_{\rm orb}^2-2v'_{\rm t}v_{\rm orb}\cos\psi,\\
v_{\rm orb}^2&=&\frac{G(M_{\rm pre}+M_2)}{a_{\rm pre}} .
\end{eqnarray}
The systemic velocity acquired by the binary depends on the kick and on the recoil from the mass loss. With $\boldsymbol{v}_1$ the velocity of the primary in the original centre-of-mass frame,
\begin{eqnarray}
\boldsymbol{V}_{\rm sys}&=&\frac{M_{\rm BH}\boldsymbol{v}_{\rm k}-\Delta M\,\boldsymbol{v}_1}{M'},\\
\boldsymbol{v}_1&=&\frac{M_2}{M_{\rm pre}+M_2}\boldsymbol{v}_{\rm orb}.
\end{eqnarray}
At fixed $a_{\rm pre}$ both speeds are smallest at $\psi=0$ and largest at $\psi=\pi$, and neither depends on the sign of the post-collapse radial velocity. Varying $\psi$ alone changes the kick at fixed CE history. We scan $\psi$ from 0 to $\pi$ and $a_{\rm pre}$ over the full interval of equation~(\ref{eq:kicksep}), endpoints included, to obtain the range of allowed kick speeds and the corresponding range of systemic speeds, $V_{\rm sys}^{\rm orb}$.

We compute $a$ from the observed period and the post-collapse masses in each of two cases. In case A we adopt the observed central values of $M_{\rm BH}$ and $M_2$ and assume that no matter is ejected; with $M_{\rm pre}=M_{\rm BH}/0.9$, neutrino emission alone accounts for $\Delta M=M_{\rm BH}/9$.
In case B we take $M_{\rm pre}$, $M_{\rm BH}$ and $M_2$ from the CE solution of smallest $\al$ with the standard winds or, where there is none, at the best wind factor (subsection~\ref{sec:search}). We adopt only the masses of that solution and vary $a_{\rm pre}$ over the full interval for those masses, so that the minimum kick can be smaller than the kick in the solution itself.

The orbit constrains the mass decrement and the kick jointly \citep{Banagiri2023}: from a circular pre-collapse orbit, mass loss alone gives $e=\Delta M/M'$. To explore this trade-off we use the observed central masses and compute the minimum kick as a function of $\Delta M$.

We next allow for a pre-collapse eccentricity $e_0$. Hydrodynamic simulations of eccentric binaries have found eccentricities as high as 0.18 at the end of the inspiral, and higher if the initial periastron lies inside the star \citep{Glanz2021}, and wide white dwarf--main-sequence binaries from \textit{Gaia}, thought to have formed through a CE, have a median eccentricity of about 0.1 \citep{Yamaguchi2024}. For each $e_0$ we minimise the kick over the pre-collapse semi-major axis and the phase at collapse, requiring the instantaneous separation to lie on both orbits. Without a kick the minimum mass decrement over all phases is
\[
\frac{\Delta M_{\rm min}}{M'}=
\left\{\begin{array}{ll}
(e-e_0)/(1+e_0) & (e\ge e_0),\\
(e_0-e)/(1-e_0) & (e<e_0),
\end{array}\right.
\]
the two branches corresponding to collapse at periastron and at apastron of the pre-collapse orbit.

We ask whether each observed orbit could result from a collapse as quiet as that inferred for VFTS~243.
As a benchmark we adopt the separate 68 per cent upper limits derived by \citet{VignaGomez2024} assuming a circular pre-collapse orbit, $10\,\kms$ for the natal kick and $1\,\Msun$ for the mass decrement, including neutrino losses.

At the observed central masses, we minimise the kick over $0\le\Delta M\le1\,\Msun$ and $0\le e_0\le e_{0,\rm max}$, taking $e_{0,\rm max}=0$, 0.2 or 0.3.
A system meets the benchmark if this minimum is at most $10\,\kms$.
For $e\le e_{0,\rm max}$, both the kick and the decrement can be zero.
We impose $\Delta M\ge M_{\rm BH}/9$ only in a separate test (subsection~\ref{sec:orbreq}).
For illustration we also give the minimum kick for a fixed $e_0=0.2$.
For the error estimates of the minimum kicks, we use the DR4 two-body eccentricity errors and the mean of the upper and lower catalogue BH mass errors, holding the period and companion mass fixed.
Error bands use 300 independent Gaussian draws per binary.

\subsection{Parameter survey}\label{sec:search}
For each of the 23 binaries we seek the smallest $\al$ for which a binary survives the CE and reproduces the observed BH mass, period and eccentricity. We adopt the metallicity of subsection~\ref{sec:sample}, start from a circular orbit and set the initial mass of the companion to its observed central value; this mass can change later, for example through wind accretion.

At a given initial primary mass $M_{\rm ZAMS}$ the binary may survive the CE only in narrow intervals of the initial period $P_0$. To locate these intervals we first hold $\al$ at 1000, the upper end of the range searched, at which the CE leaves the widest orbit and a binary survives most easily. Our main grid samples initial masses from $\max(8\,\Msun,M_{\rm BH,obs})$ to $200\,\Msun$ in logarithmic steps of 0.5--0.9 per cent and, at each mass, 100 periods spaced logarithmically from 1 to $3\times10^5$~d. Tracks are classified by the evolutionary stage of the donor at the first Roche-lobe overflow and by whether the binary survives until the BH forms. Where neighbouring periods give different classes we bisect in $\ln P_0$ to a width $\Delta\ln P_0\le10^{-5}$, following both sides where a third class appears. We then sample 16 periods in each surviving interval, or strip. A strip can be missed if it lies entirely between two grid points of the same class.

For this first selection the tolerance on the BH mass is the mean of the upper and lower errors of the observed value; since no lower error in the catalogue exceeds the corresponding upper one, this covers the whole lower range. Around the initial masses of the resulting candidates we also search the additional range allowed by the upper error. The final test uses the two errors separately. Each tolerance is at least 3 per cent of the observed BH mass.

For each candidate we then vary $\al$ between 0.01 and 1000. The observed period and the model masses of the BH and of the companion at collapse give the target semi-major axis $a$. We bisect in $\ln\al$ for the lower limit set by $a_{\rm pre}\ge a(1-e_{\rm obs})$ and test values up to 2 per cent above the lower limit and, if necessary, up to 20 per cent above it, with smaller offsets for narrow intervals. If both separation bounds of subsection~\ref{sec:kick} are met, we evolve the binary again with a kick close to the minimum required at that separation.

In the standard search, which includes BH17, we compare the model with the observations at 90 per cent of the main-sequence lifetime of the companion, estimated as $10^4(M_2/\Msun)^{-2.5}$~Myr and capped at 13~Gyr, or when the companion leaves the main sequence if that is earlier. A candidate that then matches the BH mass within the limits above, the period with $|\ln(P/P_{\rm obs})|<0.02$ and the eccentricity with $|e-e_{\rm obs}|<0.01$ is a confirmed solution. We count a confirmed solution as a CE solution if the ejection of the envelope precedes the collapse, even within the same time step (subsection~\ref{sec:code}).

For BH4 and BH17, with periods of 1.9 and 21.6~d, we also search for solutions in which the orbit immediately after the collapse differs from the present orbit. We apply the separation constraint of subsection~\ref{sec:kick} to each trial post-collapse orbit and extend the search below the value of $\al$ inferred from the present periastron distance. We follow the subsequent orbital evolution, including tides, and compare each model with the observations at up to 17 epochs from 0.3~Myr to 6~Gyr after the collapse, none later than the standard comparison epoch. We retain the standard eccentricity tolerance of 0.01 and repeat the comparison for BH17 with the uncertainty of its eccentricity in the catalogue, 0.055. For BH17 this extended search is a sensitivity test of the standard search.

For delayed explosions and complete collapse we sample $f_{\rm w}=0.4$, 0.5, \ldots, 1.0 and, except in model M, selected midpoints. For each of the 18 binaries compared with M31 we sample the same wind factors under both prescriptions. We refine selected mass and period grids near candidate minima of $\al$. The smallest $\al$ confirmed on the adopted grid is an upper bound on the minimum for our tolerances. The best wind factor minimises this product for each binary and stellar model.

\subsection{Formation without interaction}\label{sec:nonint}
Could the BH progenitor have avoided Roche-lobe overflow throughout its evolution, as proposed for BH3 by \citet{Iorio2024}?
The test assumes that the orbit has not changed since the collapse, which tides may violate for BH4 and BH17; we therefore exclude these two systems.
The separation at the collapse, $r_{\rm col}$, belongs to both the pre-collapse and the post-collapse orbit, so that $r_{\rm p,pre}\le r_{\rm col}\le D$, where $r_{\rm p,pre}$ is the periastron distance of the pre-collapse orbit and $D=a(1+e)$ is the present apastron distance.
Before the collapse the wind of the progenitor widens the orbit. For an adiabatic, isotropic wind, with $M_2$ fixed and without tides, $r_{\rm p}\,(M+M_2)$ stays constant, so that the periastron distance at time $t$ was $r_{\rm p,pre}(M_{\rm pre}+M_2)/[M(t)+M_2]$.
We assume that the binary passes through periastron at each evolutionary stage. Avoiding overflow then requires that $R(t)$ not exceed $r_{\rm L}(M(t)/M_2)$ times this distance (subsection~\ref{sec:ce}).
Converting this condition to the time of the collapse and taking the maximum over time gives $D_{\rm req}\le r_{\rm p,pre}\le D$, with
\begin{equation}
D_{\rm req}\equiv\max_t\,\frac{R(t)\,[M(t)+M_2]}{r_{\rm L}(M(t)/M_2)\,(M_{\rm pre}+M_2)}\le a(1+e).\label{eq:nonint}
\end{equation}
Here $D_{\rm req}$ is the smallest pre-collapse periastron distance that avoids overflow. It involves only the evolution of the progenitor as a single star.
For standard and halved winds we sample 15--$200\,\Msun$ in logarithmic steps of 2 per cent. For each matching track (subsection~\ref{sec:search}) we compute $a$ from its BH mass, the measured companion mass and the observed period.
If every matching track has $D_{\rm req}>D$, these models exclude formation without overflow for any initial eccentricity and kick. We record separately the cases in which no track matches the BH mass. We take the BH masses of the delayed model and repeat the test with the rapid model and with complete collapse, which change the BH mass left by a track but not its $D_{\rm req}$. Passing the test is a necessary condition.
To measure the sensitivity to the errors, we draw 4000 independent Gaussian pairs of BH mass and eccentricity, with the period and the companion mass fixed, a floor of $3\,\Msun$ on the mass and the eccentricity clipped to 0--0.99. For the Gaussian mass draws we use the mean of the quoted upper and lower errors as the standard deviation. For each draw we use all tracks whose BH mass lies within 3 per cent of the drawn value, or else the nearest track if it lies within 6 per cent, and record whether at least one of them passes; draws without a matching track count as failures.
For the systems that pass we minimise the kick over the matching tracks that satisfy equation~(\ref{eq:nonint}).
We sample the pre-collapse eccentricity $e_0$ from 0 to 0.97 in steps of 0.005, the pre-collapse periastron distance from $D_{\rm req}$ to $D$, and the separation at collapse over the range common to both orbits.
To resolve small kicks we also include solutions in which the two orbits share a periastron or an apastron.
At a given separation we minimise the velocity change by aligning the transverse velocities and choosing the same sign for the radial velocities.

\subsection{Systemic velocities from epoch radial velocities}\label{sec:epochrv}
Five binaries have \textit{Gaia} epoch radial velocities but no systemic velocity in the DR4 orbital solution.
We infer the systemic velocity $\gamma$ by fitting a constant offset to the radial-velocity curve predicted by astrometry,
\[
  v(t)=\gamma+sK[\cos(\nu(t)+\omega)+e\cos\omega],
  \qquad K=\frac{2\pi a_1\sin i}{P\sqrt{1-e^2}}.
\]
The signs $s=\pm1$ correspond to the two possible ascending nodes, which astrometry alone does not distinguish.
Here $\nu(t)$ is the true anomaly, $\omega$ the argument of periastron, $i$ the inclination, $P$ the period and $e$ the eccentricity.
With negligible light from the BH, the photocentre follows the visible star.
Its semi-major axis is $a_1=(a_0/\varpi_{\rm corr})\,{\rm au}$, with the angular semi-major axis $a_0$ and corrected parallax $\varpi_{\rm corr}$ in the same units.

For \textit{Gaia} we hold the orbit fixed and refer the observation times to J2017.5, the epoch of the orbital elements.
The median expected signal-to-noise ratio per epoch is only 1.0--1.4 across the five binaries.
We retain all measured velocities, including those flagged as invalid, and fit a two-component mixture for each sign.
The orbital component is Gaussian about $v(t)$, with an additional scatter of 0, 5, 10 or $20\,\kms$ added in quadrature to the quoted error.
The outlier component is a Gaussian centred on zero with a standard deviation of $400\,\kms$.
For each sign we maximise the likelihood over $\gamma$, the additional scatter and the outlier fraction $f_{\rm out}$.
We find the interval over which the profile log likelihood falls by at most 0.5 from its maximum, and quote its wider side as a symmetric uncertainty in $\gamma$.

We use two statistics, the gain in maximum log likelihood of the better sign over a constant velocity ($K=0$) and the absolute difference in maximum log likelihood between the signs.
Both are evaluated under the null hypothesis that the velocities are unrelated to orbital phase.
We permute the velocity--error pairs among the observation times and refit all free parameters of all three models for each of $B=1000$ permutations.
For each statistic we quote $p=(b+1)/(B+1)$, where $b$ is the number of permuted values at least as large as the observed value.
We check the method on eight binaries with $\gamma$ from the DR4 orbital solution.

We separately analyse the FEROS velocities of \citet{Mazeh2026} for BH16, BH18 and BH22 (nine, five and four epochs, respectively).
For each sign we fit $\gamma$, the orbital elements and the parallax jointly by least squares, with the elements held to their physical ranges and constrained by Gaussian priors centred on the catalogue values, with the DR4 covariance matrix.
We check the fit on BH12 and BH15, which have FEROS velocities and a systemic velocity in the DR4 orbital solution, using only the diagonal astrometric uncertainties.

\subsection{Galactic kinematics}\label{sec:galkin}
We ask whether the binaries move unusually fast compared with nearby stars, and how strong a recoil at collapse their motions allow.

We measure peculiar velocities relative to circular motion at each object's position.
For all 26 binaries and their reference stars we obtain the transverse peculiar speed $v_\perp$ from position, parallax and proper motion alone.
This speed in the plane of the sky is a lower bound on the present three-dimensional peculiar speed $v_{\rm pec}$.
For each binary, $r_\perp$ is the fraction of reference stars with a smaller $v_\perp$.
We compute the probability of obtaining a mean rank at least as high as observed if the values of $r_\perp$ are independent and uniformly distributed on $[0,1]$.

We select reference stars within 0.5~kpc of each binary from a random sample of $3\times10^5$ DR4 sources in a cone around it.
We require $\varpi/\sigma_\varpi>5$, a renormalised unit weight error below 1.4 and $G\le\max(G_{\rm comp}+1,17)$, where $G_{\rm comp}$ is the companion's apparent magnitude.
The transverse comparison requires no radial velocities.

Combining the eight systemic radial velocities from the DR4 orbital solutions with four derived from epoch spectroscopy gives us three-dimensional velocities for 12 binaries (subsection~\ref{sec:space}).
We also compare these binaries with the subset of reference stars with radial-velocity errors below $5\,\kms$.
Following Nagarajan and El-Badry (\yearcite{Nagarajan2024}), we use the median azimuthal velocity of this subset as the reference rotation for both the binary and the stars.
We report the binary's three-dimensional speed in this frame, $V_{\rm pec,local}$, and its percentile among the stars.

We repeat each comparison for the binaries with at least 100 reference stars that meet additional matching criteria, and give the results before and after matching for the same binaries.
We require agreement with the companion to within 0.75~mag in absolute $G$, 0.15~mag in $G_{\rm BP}-G_{\rm RP}$ and 0.25~dex in metallicity.
For this test we use the same DR4 low-resolution metallicity scale for all stars.

We use the Galactic potential of \citet{McMillan2017} in \texttt{galpy} 1.12.2 \citep{Bovy2015}.
We adopt $R_0=8.21$~kpc, $v_0=233.1\,\kms$, $(U,V,W)_\odot=(11.1,12.24,7.25)\,\kms$ \citep{Schoenrich2010} and $z_\odot=20.8$~pc \citep{Bennett2019}.
For all 26 systems we propagate parallax and proper-motion errors jointly using the correlations in the DR4 orbital solutions.
To allow for spectroscopic offsets we add $0.6\,\kms$, the gravitational redshift of a solar-type dwarf, in quadrature to the uncertainty in each adopted $\gamma$.

For each of the twelve binaries we integrate the Galactic orbit backwards for 1~Gyr using 200 draws from the uncertainties in parallax, proper motion and $\gamma$.
We draw $\gamma$ independently of the astrometric quantities.
We record the maximum height $z_{\max}$ above the plane and compute the Galactic orbital eccentricity $e_{\rm G}=(r_{\max}-r_{\min})/(r_{\max}+r_{\min})$ from the largest and smallest Galactocentric distances.

For the 18 binaries of near-solar metallicity with periods above 100~d, we use the present-day velocities of nearby stars to model how the binaries would move without a recoil. This approximates the cumulative effect of disc heating.
We initialise an exponential disc of scale length 2.6~kpc with 13 components spanning radial velocity dispersions of 12--$110\,\kms$ at $R_0$, which decline outwards with a scale length of 8~kpc. We evolve the stars in the Galactic potential for 1.6--2.4~Gyr, give them an isotropically directed recoil and sample their orbits uniformly in time 0.2--8~Gyr later.
For each binary we fit the zero-recoil model to the three-dimensional velocities of its reference stars within 0.5~kpc by expectation maximisation. We keep the fitted component amplitudes fixed as we vary the recoil speed.

At each recoil speed we select mock stars within 0.3~kpc in $R$ and 0.08~kpc in $|z|$ of each binary and normalise their velocity distribution to unit integral. We average over $(v_R,v_z)$ and $(-v_R,-v_z)$ at fixed $v_\phi$.
We estimate the density at the observed peculiar velocity using Gaussian kernels of width $8\,\kms$ in three dimensions for the eight binaries with $\gamma$ and $6\,\kms$ in the plane of the sky for the other ten. We average over the nominal velocity and 200 draws from the measurement errors. To check the zero-recoil fit we also estimate the density directly from the reference stars in the same way.
We multiply the 18 densities and take the 95th percentile of the posterior as the upper limit. For a common recoil speed $V_{\rm sys}$ we adopt a uniform prior from 0 to $200\,\kms$.
For a common natal kick speed $v_{\rm k}$ we instead evaluate each density at $V_{{\rm sys},i}\simeq M_{{\rm BH},i}v_{\rm k}/M'_i$ (case~A, subsection~\ref{sec:kick}). Assuming circular pre-collapse orbits, we use the orbital constraints only to set the bounds of a uniform prior on $v_{\rm k}$.

\subsection{Tests with M31 red supergiants and the \textit{Gaia} DR4 sample}\label{sec:m31gaia}
The donor's core mass affects both its luminosity and the mass of the BH it leaves.
We first ask whether individual binaries can form from red supergiants no brighter than those observed in M31.
We then include red-supergiant donors of all luminosities and ask whether the predicted detections reproduce the scarcity of light BHs.

\subsubsection{Individual donors and the M31 luminosity function}
We use the brightest secure red supergiant in M31 as an empirical reference.
McDonald, Davies, and Beasor (\yearcite{McDonald2022}) measure $\log_{10}(L/L_\odot)=5.53\pm0.03$ for this star.
They find one brighter candidate, at $5.75\pm0.11$, which is also classified as a red supergiant.
However, its proper motion differs from that of M31 at the $2\sigma$ level and its radial velocity overlaps those of foreground stars, so it may be a foreground star rather than a member of M31.
We therefore adopt 5.53 as the limit.

Here a red-supergiant donor fills its Roche lobe on the early asymptotic giant branch, after core helium burning.
We focus on these donors because a star at this stage can retain a low-mass envelope at a large radius, which for constant $\lambda$ is the easiest for a low-mass companion to eject.
Of the 23 systems with measured metallicities we exclude the metal-poor binaries BH3, BH5 and BH15, BH4 with its separate orbital criterion, and BH18, for which we find no such solution on the main wind grid ($0.4\le f_{\rm w}\le1$).
For each of the remaining 18 systems, which we call the red-supergiant sample, we ask whether any confirmed solution reproduces the BH mass and orbit with a donor at or below the limit at CE onset.
Any cuts on $\al$, $\alpha$ (subsection~\ref{sec:alpha}) or the time $\Delta t$ from CE onset to collapse must hold for that same solution.

We model the luminosity function of cool supergiants using single stars of initial mass 8--$150\,\Msun$.
For each metallicity and wind strength we weight the time spent at $T_{\rm eff}<4500$~K by a Salpeter mass function for a constant star-formation rate.
We normalise the total count above $\log_{10}(L/L_\odot)=5$ to the 117 stars in M31 and retain this normalisation when isolating the contribution after core helium burning.

\subsubsection{Binary population}
For each population model we evolve initially circular binaries on a logarithmic grid of 121 primary masses (18--$60\,\Msun$) and 1200 periods (30--$3\times10^4$~d).
We adopt a Salpeter primary mass function and uniform distributions in log period and initial mass ratio $q$ (secondary to primary).
For a fixed interval in companion mass, a uniform distribution in $q$ gives a weight inversely proportional to the initial primary mass.
For a $1\,\Msun$ companion we combine $f_{\rm w}=0.4$, 0.5, 0.6, 0.7 and 1.0 with $\al=1$, 3 and 10 at each of $Z=0.008$, 0.014 and 0.02.
At $Z=0.02$ and $\al=3$ we also use companions of 0.6 and $2\,\Msun$ for $f_{\rm w}=0.4$ and 0.5.
We test the lower end of the range of $\al$ with additional grids at $\al=0.3$.

We first evolve the binaries without kicks.
For the grids with a $1\,\Msun$ companion we then apply isotropic kicks to the saved pre-collapse binaries, including those that mass loss alone would disrupt (subsection~\ref{sec:kick}).
We use a fixed speed of $50\,\kms$ or a Maxwellian with one-dimensional dispersion $265\,\kms$ \citep{Hobbs2005}.
We take the latter speeds unchanged (unscaled) or multiply them by $1.4\,\Msun/M_{\rm BH}$ (momentum scaling; \cite{Repetto2012}) or by $1-f_{\rm fb}$ (fallback scaling), where $f_{\rm fb}$ is the fallback fraction \citep{Fryer2012}.
Only the last scaling forces the kick to vanish for complete collapse.
We also try fixed speeds of 20 and $30\,\kms$ for complete collapse and of 10, 20, 30 and $40\,\kms$ for the delayed model. We sample 4096 directions per binary for fixed speeds and 64 per speed bin for a Maxwellian (64 weighted bins).

We select systems that survive a CE with a red supergiant and remain bound after collapse with a main-sequence companion and a period of 100--5000~d.
In the kick calculations we require the companion, assigned a radius of $1\,R_\odot$, to fit within its Roche lobe at post-collapse periastron.
We take the post-collapse orbit as the present one.
The period cut excludes BH17 (22~d), leaving 17 systems for comparison.
Our code treats CE ejection as instantaneous, so the baseline calculation includes collapse in the same time step as CE onset.
We repeat both tests requiring at least 1 or 3~kyr between CE onset and collapse, and the individual test also with a 10~kyr minimum.

BH13 has the lowest measured BH mass, $6.03\,\Msun$. How often would 17 detections include no measured BH mass below this value and enough luminous donors to explain the individual binaries?
For each remnant prescription and time cut, we report this joint probability only if all 17 binaries retain red-supergiant solutions.
We count the binaries in which every confirmed solution of this type requires a donor above the M31 limit.
This count, $N_{\rm req}$, is the minimum number of luminous donors among the solutions found.

We compare the original population weights with weights reduced for luminous donors to reflect their scarcity in M31.
For this illustrative reweighting we count the single candidate above the M31 limit as one star ($n=1$) or use the one-sided 95 per cent Poisson upper limit for one count ($n=4.74$).
Let $N_{\rm mod}$ be the predicted number of single cool supergiants between the limit and the brightest donor contributing to the sample for each model, at the same $Z$ and $f_{\rm w}$.
For this test we multiply the weights of binaries with donors above the limit by $\min(1,n/N_{\rm mod})$, leave the other weights unchanged and renormalise the population.
This is an illustration because star counts constrain the duration of the luminous phase, whereas a binary need only interact during it.

\subsubsection{Selection and comparison with DR4}
We estimate effective volumes by simulating and fitting DR4 epoch astrometry with \textsc{gaiamock} \citep{ElBadry2024gm,Rowan2026}, using a disc scale height of 300~pc for all kick prescriptions.
The DR4 orbital filters include $\varpi/\sigma_\varpi>\max(7,700\,P^{-2/3})$ for $P$ in days and $a_0/\sigma_{a_0}>5$ \citep{Arenou2026}.

We weight model binaries by their detection volumes and compare the predicted counts with the unweighted counts in the observed sample.
For the grids with a $1\,\Msun$ companion we use the median extinction-corrected absolute magnitude of the observed companions, $M_G=4.35$.
We interpolate the logarithm of the detection volume linearly in $\log P$, $e$ and $\log M_{\rm BH}$. For $e>0.98$ we use the volume at $e=0.98$.
These volumes include extinction and approximate the cuts of \citet{Mazeh2026} on the astrometric mass function ($f_{\rm M}>2\,\Msun$) and the minimum unseen mass (more than twice the visible mass).
This approximation omits subsequent reliability checks and treats the combined astrometric and spectroscopic solutions of BH12 and BH26 like astrometric solutions.

For the joint test we divide the detectable population into four groups according to whether the donor exceeds the M31 limit and whether the measured BH mass falls below $6.03\,\Msun$.
At each true mass we average Gaussian measurement probabilities over the 17 fractional mass errors (2--28 per cent).
We evaluate the volume at the true mass and neglect correlations between measurement error and selection.

We choose $(f_{\rm w},\al)$ independently at each grid metallicity and interpolate the four fractions in $\log Z$, using the nearest endpoint outside the grid ($Z=0.02$ for five of the 17 binaries).
To limit the influence of sparsely sampled grids, we require at least 100 model binaries with non-zero detection weight per grid.
Assuming independent draws, we first compute the probability of measuring no BH mass below $6.03\,\Msun$.
We multiply this by the conditional probability of at least $N_{\rm req}$ donors above the limit given that outcome, using the Poisson binomial distribution.
We maximise the joint probability at fixed sample size and metallicities, then repeat with one $(f_{\rm w},\al)$ pair for all three metallicities.
Expected counts span all grid combinations. For each count separately we report the most favourable Poisson binomial probability, which may occur at a different grid combination.

\section{Results}\label{sec:results}
\subsection{Required $\al$ with the standard winds}\label{sec:std}
With the standard winds ($f_{\rm w}=1$) and delayed explosions we find CE solutions for 16 of the 23 binaries at their adopted metallicities (table~\ref{tab:al}).
These are the three metal-poor binaries and 13 of the 20 binaries of near-solar metallicity.
The standard search yields 15 of these systems.
Only BH4 requires the extended search to account for tides after collapse (subsection~\ref{sec:search}).

These 20 binaries pose two distinct problems.
For seven (table~\ref{tab:thr}), the BHs come out too light. The heaviest BH among the interacting binaries that survive to collapse in our initial search ($\al=1000$) has 4.1--$9.2\,\Msun$, in each case below the observed mass range.
For BH14 and BH19 this maximum occurs at the most massive progenitor explored, near $200\,\Msun$ (subsection~\ref{sec:search}), leaving more massive progenitors untested.
For eight of the 13 with solutions, the difficulty is to eject the envelope and keep the orbit wide.
Even in the solutions with the smallest $\al$, which require $\al=24$--52, their donors have envelopes of 28--$39\,\Msun$ at CE onset.

Among the three metal-poor systems, BH5 and BH15 have solutions with both stellar models, and BH3 only with model M.
In model L, some progenitors reproduce the BH mass of BH3, but even with $\al=1000$ none leaves a pre-collapse separation as large as the periastron distance of the present orbit.
For BH15 the minimum in this model is as high as $\al=612$. In all confirmed standard-wind solutions for BH15 in model L the donor fills its Roche lobe near the onset of core helium burning, with 39--$40\,\Msun$ of envelope.

Where both models yield solutions, we use the lower of the two minima to compare systems.
Only BH5 and BH4 have minima well below unity (0.29 and 0.42).
BH17 lies close to unity (0.998), and five others have minima of 2.6--7.2.

In the standard-wind solutions with the smallest $\al$ (table~\ref{tab:appsol}), the donors enter the CE during core helium burning.
The sole exception is BH5 in model M, whose donor has completed core helium burning.
Of the 15 systems with solutions in the standard search at $f_{\rm w}=1$, all but BH3 also admit Hertzsprung-gap donors (BH5 only in model M).
None of these donors gives the minimum $\al$.

The period refinement in subsection~\ref{sec:search} resolves solutions that the initial grid would miss.
For BH1 at $M_{\rm ZAMS}=90.246\,\Msun$, the confirmed solutions with core-helium-burning donors span only $P_0=1167.9$--$1171.4$~d, entirely between two adjacent grid points.

Tides have little effect on the orbit of BH17 after collapse.
For BH4, however, tides substantially reduce the eccentricity in the solutions that minimise $\al$ at each wind factor.
For BH17 the eccentricity changes by less than $10^{-5}$ after collapse in the solutions examined.
The extended search lowers the minimum $\al$ by about 1.1 per cent at each of the nine wind factors, mainly because it admits post-collapse eccentricities near 0.012, the upper end allowed by the tolerance on the eccentricity.
With the tolerance widened to the catalogue uncertainty of 0.055, the standard-wind minimum is 0.944.
Tables~\ref{tab:al} and \ref{tab:appsol} retain the standard-search value for BH17.

For BH4 the standard search finds no solution even on a finer initial grid.
With the standard winds the extended search gives a minimum $\al=0.416$ at 100~Myr after collapse, when tides have reduced the eccentricity from 0.50 to 0.027.
Across the nine wind factors the minima fall at 70--160~Myr, for post-collapse eccentricities of 0.4--0.8.
These times depend on the tidal model, the sampled epochs and the adopted tolerance of 0.01 around the measured eccentricity of $0.031\pm0.008$.
Underestimated radial-velocity errors could account for the apparent eccentricity \citep{Mazeh2026}, and we have not tested a circular present orbit.

\begin{table}
  \tbl{Minimum confirmed $\al$ (delayed explosions, $\lambda=1$) with the standard winds and at the best wind factor.\footnotemark[$*$] }{%
  \setlength{\tabcolsep}{3pt}\begin{tabular}{lccccc}
      \hline
      System & $Z$ & $\al$ ($f_{\rm w}=1$) & best $f_{\rm w}$ & $\al$ (best) & Donor (best)\\
      \hline
BH1 & 0.015 & 7.2 & 0.6 & 0.30 & RSG\\
BH2 & 0.014 & 24 & 0.6 & 1.4 & RSG\\
BH3 & $2.7\times10^{-4}$ & --/4.0 & 0.7/0.8 & 1.6/3.7 & CHeB\\
BH4\footnotemark[$\ddag$] & 0.014 & 0.42 & 0.65 & 0.014 & RSG\\
BH5 & $1.1\times10^{-3}$ & 0.42/0.29 & 0.9/1.0 & 0.36/0.29 & CHeB/YSG\footnotemark[$\S$]\\
BH6 & \ldots & \multicolumn{4}{c}{not modelled\footnotemark[$\dag$]}\\
BH7 & 0.011 & 52 & 0.55 & 3.3 & RSG\\
BH8 & 0.019 & -- & 0.45 & 1.9 & RSG\\
BH9 & 0.0089 & 25 & 0.75 & 0.84 & RSG\\
BH10 & \ldots & \multicolumn{4}{c}{not modelled\footnotemark[$\dag$]}\\
BH11 & 0.027 & -- & 0.4 & 0.09 & RSG\\
BH12 & 0.016 & 28 & 0.55 & 2.2 & RSG\\
BH13 & 0.016 & 26 & 0.8 & 0.93 & RSG\\
BH14 & 0.030 & -- & 0.4 & 0.44 & RSG\\
BH15 & $1.2\times10^{-3}$ & 612/6.3 & 0.8/0.8 & 3.4/5.8 & RSG/CHeB\\
BH16 & 0.020 & 2.6 & 0.55 & 0.11 & RSG\\
BH17 & 0.020 & 0.998 & 0.6 & 0.04 & RSG\\
BH18 & 0.021 & -- & 0.4 & 78 & CHeB\\
BH19 & 0.030 & -- & 0.45 & 0.79 & RSG\\
BH20 & 0.0081 & 36 & 0.95 & 1.2 & RSG\\
BH21 & \ldots & \multicolumn{4}{c}{not modelled\footnotemark[$\dag$]}\\
BH22 & 0.017 & -- & 0.5 & 0.10 & RSG\\
BH23 & 0.023 & 6.6 & 0.55 & 0.28 & RSG\\
BH24 & 0.0089 & 25 & 0.75 & 0.81 & RSG\\
BH25 & 0.016 & 36 & 0.65 & 1.6 & RSG\\
BH26 & 0.029 & -- & 0.4 & 1.2 & RSG\\
      \hline
    \end{tabular}}\label{tab:al}
\begin{tabnote}
\footnotemark[$*$] We sampled $f_{\rm w}=0.4$, 0.5, \ldots, 1.0 and, except for model M, selected midpoints between adjacent grid values; the best wind factor gives the smallest confirmed $\al$ for each system and stellar model. ``--'': no confirmed solution; ``\ldots'': not available. BH17: minimum of the standard search.
The last column gives the donor type at CE onset for the best wind factor.
RSG = red supergiant on the early asymptotic giant branch, CHeB = core helium burning.
See table~\ref{tab:appsol} for the donors with the standard winds.
For the three metal-poor systems (BH3, BH5, BH15) the values are given as model L/model M; models L and M assume stronger and weaker convective overshooting, respectively (subsection~\ref{sec:code}). \\
\footnotemark[$\dag$] The catalogue assumes masses for the hot subdwarfs (BH6, BH10) and the white dwarf (BH21) and gives no metallicities for them. \\
\footnotemark[$\ddag$] Solutions from post-collapse orbits that differ from the present one (subsection~\ref{sec:search}), found at times up to 160~Myr after the collapse. \\
\footnotemark[$\S$] YSG: a yellow supergiant after core helium burning ($T_{\rm eff}\ge4500$~K).
\end{tabnote}
\end{table}

\subsection{Metallicity and wind strength}\label{sec:wind}
At near-solar metallicity, weaker winds allow less massive stars to form BHs in the observed mass range.
These stars can retain part of their hydrogen envelope until after core helium burning and enter the CE as red supergiants.
These late interactions account for the large decrease in the minimum $\al$ in table~\ref{tab:al} and figure~\ref{fig:al}.

\subsubsection{Two branches of CE solutions}
For the seven systems without a solution under standard winds, we first ask how much the winds must weaken for \emph{any} CE solution to appear.
At the adopted metallicities, the largest wind factor that gives a solution ranges from 0.40 to 0.90 (table~\ref{tab:thr}).
Reducing $Z$ instead, with the standard winds, gives the same fractional thresholds to the resolution of the search.
A red-supergiant solution can require a further reduction in wind strength.
On the main wind grid, for example, BH8 admits a core-helium-burning donor at $f_{\rm w}=0.80$, but the largest wind factor allowing a red-supergiant donor is 0.45.

\begin{table}
  \tbl{Largest sampled metallicity or wind factor giving a CE solution with delayed explosions for the seven systems without one at the adopted metallicity and standard winds.\footnotemark[$*$]}{%
  \setlength{\tabcolsep}{3.3pt}\begin{tabular}{lccccc}
    \hline
    System & [M/H]$_{\rm cat}$ & $Z/Z_{\rm adopted}$ & [M/H]$_{\rm th}$ & $f_{\rm w}$ & $f_{\rm w}$ \\
           & & & & any CE & RSG \\
    \hline
    BH8  & $-0.03$ & 0.80 & $-0.13$ & 0.80 & 0.45\\
    BH11 & $+0.13$ & 0.75 & $+0.01$ & 0.75 & 0.45\\
    BH14 & $+0.32$ & 0.55 & $-0.08$ & 0.55 & 0.40\\
    BH18 & $+0.03$ & 0.40 & $-0.37$ & 0.40 & --\\
    BH19 & $+0.32$ & 0.70 & $+0.02$ & 0.70 & 0.50\\
    BH22 & $-0.07$ & 0.90 & $-0.12$ & 0.90 & 0.50\\
    BH26 & $+0.16$ & 0.65 & $-0.03$ & 0.65 & 0.45\\
    \hline
  \end{tabular}}\label{tab:thr}
\begin{tabnote}
\footnotemark[$*$] Column 2 gives the catalogue metallicity.
Columns 3 and 4 give the threshold for any CE solution at $f_{\rm w}=1$, in units of the adopted $Z$ and as $\log_{10}(Z/0.02)$.
For BH14 and BH19 we cap the adopted $Z$ at 0.03.
Columns 5 and 6 give the largest $f_{\rm w}$ at the adopted $Z$ for any CE solution and for a red-supergiant (RSG) donor, respectively.
We sampled the thresholds in steps of 0.05. The dash indicates no such solution on the main grid ($0.4\le f_{\rm w}\le1$).
\end{tabnote}
\end{table}

On the branch present under standard winds, weaker winds generally leave a more massive envelope to eject and increase the required $\al$.
For BH1, the minimum for donors undergoing core helium burning rises from 7.2 at $f_{\rm w}=1$ to 11.2 at 0.6.
At the same wind factor of 0.6, a $32\,\Msun$ progenitor instead enters the CE after core helium burning and gives $\al=0.30$.
At $f_{\rm w}=0.5$ the minimum on this red-supergiant branch rises to 1.34.

The late interaction eases both problems of subsection~\ref{sec:std}.
All eight systems with minima of $\al=24$--52 under standard winds reach 0.8--3.3 at their individual best wind factors.
At CE onset their donors have radii similar to those in the standard-wind solutions but retain only 1.2--$2.3\,\Msun$ of envelope, compared with 28--$39\,\Msun$ under standard winds.
Weaker winds also bring the BH masses into the observed range for the seven systems without a solution under standard winds (table~\ref{tab:thr}), and six of them then have red-supergiant solutions with minima of $\al=0.09$--1.9.
The exception, BH18, contains the most massive BH in the near-solar sample. At its adopted metallicity the only wind factor on our main grid that gives a solution is $f_{\rm w}=0.4$.
The minimum is $\al=78$ for a donor still burning helium in its core, with $41\,\Msun$ of envelope.

\begin{figure*}
 \begin{center}
  \includegraphics[width=117mm]{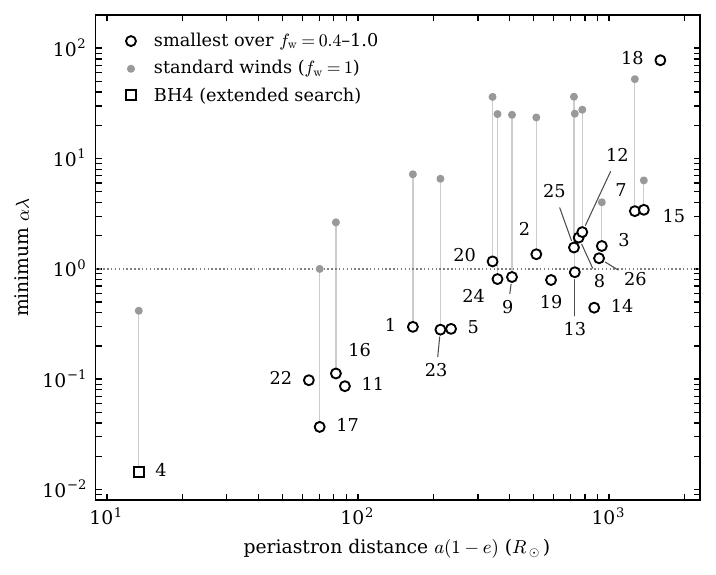}
 \end{center}
\caption{Minimum confirmed $\al$ for delayed explosions versus present periastron distance, computed from the observed period, eccentricity and central mass estimates.
Open symbols give the minima on the main wind grid, $0.4\le f_{\rm w}\le 1$ (table~\ref{tab:al}).
The square marks BH4, for which we use the extended search. We retain the standard search for BH17.
Grey dots joined to the open symbols give the standard-wind minima of the 16 systems with such solutions. For BH5 the two minima coincide.
Each minimum for BH3, BH5 and BH15 includes a choice of stellar model. For BH3 and BH15 the grey dot comes from model M and the open circle from model L.
Numbers identify individual binaries. The dotted line marks $\al=1$.
\par\noindent{Alt text: The open symbols rise from BH4 at the lower left to BH18 at the upper right. Several grey dots lie more than an order of magnitude above the corresponding open symbols.}
}\label{fig:al}
\end{figure*}

Figure~\ref{fig:al} shows how the orbit and the donor together constrain $\al$.
The minima on the main wind grid tend to increase with the present periastron distance.
If the orbit has changed little since BH formation, the present periastron distance $a(1-e)$ sets a lower bound on the separation at collapse [equation~(\ref{eq:kicksep})].
Winds can widen the orbit between envelope ejection and collapse.
For fixed conditions at CE onset, less orbital shrinkage during the CE releases less energy and requires a larger $\al$ [equation~(\ref{eq:al})].
Despite its larger periastron distance ($871$ versus $781\,R_\odot$), BH14 has a smaller minimum $\al$ than BH12 (0.44 versus 2.15).
In the solutions giving these minima, BH14 has a lighter donor envelope at CE onset ($1.0$ versus $2.3\,\Msun$) and a more massive companion.

\subsubsection{Wind strength and donor properties}
We consider the 18 systems in the red-supergiant sample defined in subsection~\ref{sec:m31gaia}, excluding BH4 and BH18 from the 20 binaries of near-solar metallicity.
For delayed explosions on the adopted grid, the largest $f_{\rm w}$ giving a red-supergiant solution tends to decrease with increasing metallicity and, at similar metallicity, with increasing BH mass.
It ranges from 0.75 to 0.95 at $Z\simeq0.008$--0.009 and from 0.40 to 0.60 at $Z\simeq0.02$--0.03.
In 14 of the 18 systems the smallest $\al$ occurs at this largest factor and in the other four it occurs one step of 0.05 below it.
The spacing of the wind grid therefore matters. For BH8 and BH12, adding midpoints to the original grid of spacing 0.1 lowered the minimum by about a factor of two.

For delayed explosions, the red-supergiant progenitors in the 18 systems span 25--$40\,\Msun$ in initial mass.
In the solutions with the smallest $\al$ (table~\ref{tab:appsol}) they span 26--$37\,\Msun$.
At CE onset their envelopes contain 1.0--$2.7\,\Msun$ above cores of 9.5--$15\,\Msun$.
Their radii are 1700--$2600\,R_\odot$ and their effective temperatures are 3000--3500~K.
More luminous donors tend to leave more massive BHs because both luminosity and BH mass increase with core mass. The luminosities span $\log(L/L_\odot)=5.52$--5.84 (median 5.68), compared with 5.42--5.90 over all red-supergiant solutions.
By CE onset the donors have spent 0.6--0.8~Myr as cool supergiants.
In the delayed model, all red-supergiant solutions for these 18 systems place CE onset within 18~kyr of collapse.
In 14 of the 18 minimum-$\al$ solutions the code places both events in the same time step.
The two branches differ in envelope structure and hence in $\lambda$, so the change in $\al$ alone does not measure a change in CE efficiency (subsection~\ref{sec:alpha}).

Could heavier remnants open this branch without weaker winds? Only in part.
With standard winds we find red-supergiant solutions for none of the 18 systems with the delayed prescription, for four with the rapid one and for six with complete collapse, of which only three reach $\al\le1$.
The other twelve need weaker winds even with complete collapse.

We also tested which winds control the appearance of red-supergiant solutions.
In lower-resolution surveys of BH1, BH2, BH9 and BH16, halving only the winds of cool hydrogen-rich stars ($T_{\rm eff}<12500$~K) gives red-supergiant solutions, whereas halving only those of hotter hydrogen-rich stars or only those of helium stars does not.
For six of the seven systems in table~\ref{tab:thr}, reducing only the cool-star winds to 0.4 or 0.5 of their standard rates gives red-supergiant solutions.
The minima differ by less than 7 per cent from those obtained by scaling all winds by the same factor.
For BH18, reducing only the cool-star winds to 0.4 of their standard rates yields no solution.

For delayed explosions, and with model L for the three metal-poor systems, how many binaries can reach $\al<1$ with a single wind factor?
At $f_{\rm w}=0.4$ all 23 systems have CE solutions, BH4 through the extended search, but only six reach $\al<1$, all with red-supergiant donors (table~\ref{tab:fw}).
No other factor tested for all systems gives more than six.
Choosing the wind factor separately for each system raises the count to 13. Twelve of these have red-supergiant donors, and the donor of BH5 is still burning helium in its core.

\begin{table}
  \tbl{Minimum confirmed $\al$ and donor type if the same wind factor is applied to all systems (delayed explosions; model L for BH3, BH5 and BH15).\footnotemark[$*$] }{%
  \begin{tabular}{lcccc}
      \hline
      System & $f_{\rm w}=1.0$ & 0.7 & 0.5 & 0.4\\
      \hline
BH1 & 7.2 C & 10 C & 1.3 R & 2.4 R\\
BH2 & 24 C & 34 C & 4.6 R & 8.4 R\\
BH3 & -- & 1.6 C & 17 R & 29 R\\
BH4 & 0.42 C & 0.45 C & 0.06 R & 0.11 R\\
BH5 & 0.42 C & 0.41 C & 3.6 R & 6.6 R\\
BH7 & 52 C & 72 C & 3.4 R & 3.6 R\\
BH8 & -- & 26 C & 36 C & 3.7 R\\
BH9 & 25 C & 0.87 R & 2.7 R & 5.7 R\\
BH11 & -- & 2.8 C & 4.0 C & 0.09 R\\
BH12 & 28 C & 43 H & 4.8 R & 9.8 R\\
BH13 & 26 C & 0.98 R & 6.1 R & 10 R\\
BH14 & -- & -- & 19 C & 0.44 R\\
BH15 & 612 C & 9.1 R & 37 R & 56 C\\
BH16 & 2.6 C & 4.0 C & 0.12 R & 0.76 R\\
BH17 & 0.998 C & 1.5 C & 0.04 R & 0.25 R\\
BH18 & -- & -- & -- & 78 C\\
BH19 & -- & 23 C & 0.81 R & 2.1 R\\
BH20 & 36 C & 4.3 R & 9.8 R & 13 R\\
BH22 & -- & 2.8 C & 0.10 R & 0.21 R\\
BH23 & 6.6 C & 9.2 C & 0.29 R & 1.1 R\\
BH24 & 25 C & 0.85 R & 4.8 R & 7.6 R\\
BH25 & 36 C & 54 C & 8.5 R & 15 R\\
BH26 & -- & -- & 53 C & 1.2 R\\
      \hline
    \end{tabular}}\label{tab:fw}
\begin{tabnote}
\footnotemark[$*$] R = donor past core helium burning, a red supergiant (of 4100--4300~K and $10^{5.9}$--$10^{6.3}\,L_\odot$ for the metal-poor BH3, BH5 and BH15). C = donor undergoing core helium burning. H = donor in the Hertzsprung gap. A dash indicates no confirmed solution.
\end{tabnote}
\end{table}

The three metal-poor systems (BH3, BH5 and BH15) already have solutions under standard winds in at least one stellar model.
For BH3, model L gives solutions only for $f_{\rm w}\le0.8$.
Its minimum $\al$ falls from 39 at 0.8 to 1.6 at 0.7 and rises to 7.4 at 0.6.
For BH15 in model L, reducing $f_{\rm w}$ from 1 to 0.9 lowers the minimum $\al$ from 612 to 9.2.
A different progenitor then fills its Roche lobe late in core helium burning, with only $1.7\,\Msun$ of envelope. Its larger radius and lower mass reduce $M_{\rm d}M_{\rm env}/R_{\rm d}$ [equation~(\ref{eq:ce})] by a factor of 63.
For each of these three systems, the donor in the minimum-$\al$ solution is still burning helium in its core in at least one of the two stellar models (table~\ref{tab:appsol}).

\subsubsection{Sensitivity to the metallicity scale}
We compare the adopted metallicities with the XP-based estimates of Andrae, Rix, and Chandra (\yearcite{Andrae2023}) as tabulated by Gholamhoseinian and Wadekar (\yearcite{Gholamhoseinian2026}).
Such estimates are available for 21 systems, of which BH15 and BH20 have the same value on both scales. For BH14 and BH17, Gholamhoseinian and Wadekar retain the catalogue values.
Could the metallicity scale alone explain why seven systems lack a CE solution with standard winds?
Six of them have an alternative estimate. With it BH11, BH19, BH22 and BH26 gain solutions, all with donors undergoing core helium burning, whereas BH8 and BH18 still have none (table~\ref{tab:appaltz}).
For BH14 we cannot make this comparison.

The alternative metallicities allow red-supergiant solutions even with the standard winds for BH7, BH9, BH13 and BH25.
Their minima fall from 25--52 to 1.1--6.8.
The change can also go in the opposite direction.
For BH5, the minimum rises from 0.42 in model L to 18 as [M/H] increases from $-1.26$ to $-0.42$.
This change also takes BH5 from the metal-poor fitting formulae to the standard BSE formulae (subsection~\ref{sec:code}).

For 17 longer-period binaries the two scales differ and we have results on both at $f_{\rm w}=1$, 0.7 and 0.5.
The later branch is not tied to the adopted scale. On the alternative one, 15 of the 17 have donors past core helium burning at one or both of the weaker wind factors.
The required $\al$ can rise or fall (table~\ref{tab:appaltz}).

\subsection{Luminosities of the red-supergiant donors}\label{sec:res_lum}
\subsubsection{Donor luminosities in individual binaries}
\begin{figure*}
 \begin{center}
  \includegraphics[width=114mm]{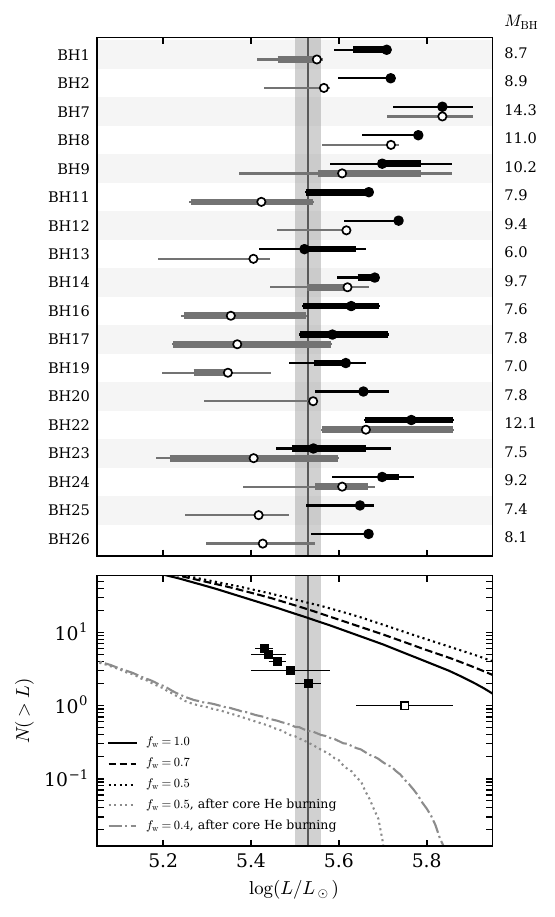}
 \end{center}
\caption{Donor luminosities at CE onset and the luminosity function of cool supergiants.
The line and shaded band mark the luminosity of the brightest secure red supergiant in M31 and its measurement uncertainty, $\log(L/L_\odot)=5.53\pm0.03$ \citep{McDonald2022}.
In the upper panel, thin bars span the confirmed red-supergiant solutions over the wind grid, thick bars the subset with $\al\le1$, and circles mark the solution of smallest $\al$.
The intervals may contain gaps.
Black bars and filled circles show the delayed model, grey bars and open circles complete collapse. The masses on the right are the observed BH masses in $\Msun$.
In the lower panel, black curves give cumulative counts of single stars with $T_{\rm eff}<4500$~K at $Z=0.02$ for constant star formation and the wind factors in the legend, normalised to 117 above $\log(L/L_\odot)=5$.
Grey curves show the contribution after core helium burning with the same normalisation.
Squares show the six brightest M31 entries at their luminosity ranks \citep{McDonald2022}. The open square has uncertain membership.
\par\noindent{Alt text: In the upper panel seven black and fifteen grey bars reach the M31 reference luminosity or extend to its left. In the lower panel the black curves lie above the M31 points. The grey curves fall below one star at the reference luminosity.}
}\label{fig:lum}
\end{figure*}

Can the BH mass and orbit be reproduced with a donor no brighter than the brightest secure red supergiant in M31, $\log(L/L_\odot)=5.53$ (subsection~\ref{sec:m31gaia})?
For each of the 18 systems in the red-supergiant sample we search all confirmed red-supergiant solutions, and we count the system once if any of its donors satisfies this limit at CE onset.
Seven systems pass for delayed explosions and fifteen for complete collapse, if we place no condition on the time between CE onset and collapse (figure~\ref{fig:lum}, upper panel).
Complete collapse allows a star with a less massive core to produce the same BH mass, so the donor can be fainter.

The donor requiring the smallest $\al$ need not be the faintest.
If we select the minimum-$\al$ solution in each binary, BH13 alone meets the limit for delayed explosions. For complete collapse the donor luminosities then span $\log(L/L_\odot)=5.35$--5.84 and eight systems meet the limit.
For BH11 in the delayed model, imposing the luminosity limit raises the minimum $\al$ from 0.086 to 0.63 at the same $f_{\rm w}=0.4$.

Only BH7, BH8 and BH22 have no donor within the limit in either model.
Their faintest donors for complete collapse have $\log(L/L_\odot)=5.713$, 5.563 and 5.562, respectively.
Changing the reference value to 5.50 or 5.56 changes the count of systems with a sufficiently faint donor from seven to three or nine in the delayed model.
It remains fifteen in complete collapse, although BH8 and BH22 miss 5.56 by only 0.003 and 0.002~dex on our grid.

We use $\al\le1$ as a benchmark for the product. Inferring the efficiency $\alpha$ requires a value of $\lambda$ for each donor (subsection~\ref{sec:alpha}).
The gain from complete collapse is smaller if the same donor must also satisfy $\al\le1$. Five systems then qualify for delayed explosions and seven for complete collapse (table~\ref{tab:simul}).
At a common wind factor of $f_{\rm w}=0.4$, all 18 systems have red-supergiant solutions under both prescriptions.
The luminosity counts remain seven and fifteen, but in each model only BH11 and BH17 satisfy both the luminosity limit and $\al\le1$.

We again allow the wind factor to vary among systems and test how the time available for ejection affects the luminosity counts.
If the CE must start at least 3~kyr before collapse, the number of systems with a sufficiently faint donor falls from fifteen to eight for complete collapse and remains seven for delayed explosions.
Only 13 systems then retain any red-supergiant solution for complete collapse, compared with all 18 for delayed explosions (table~\ref{tab:simul}).

\begin{table}
  \tbl{Number of systems with at least one red-supergiant solution meeting all the stated conditions, out of 18.\footnotemark[$*$] }{%
  \setlength{\tabcolsep}{2.7pt}\begin{tabular}{lcccccccc}
      \hline
       & \multicolumn{4}{c}{Delayed explosions} & \multicolumn{4}{c}{Complete collapse}\\
      $\Delta t$ (kyr) & $\ge0$ & $\ge1$ & $\ge3$ & $\ge10$ & $\ge0$ & $\ge1$ & $\ge3$ & $\ge10$\\
      \hline
Any solution & 18 & 18 & 18 & 10 & 18 & 15 & 13 & 3\\
$\al\le1$ & 11 & 8 & 7 & 5 & 11 & 6 & 5 & 2\\
$\log L\le5.53$ & 7 & 7 & 7 & 3 & 15 & 12 & 8 & 1\\
$\log L\le5.53$, $\al\le1$ & 5 & 4 & 3 & 1 & 7 & 4 & 4 & 1\\
$\log L\le5.70$ & 17 & 17 & 17 & 10 & 17 & 14 & 12 & 3\\
$\log L\le5.70$, $\al\le1$ & 11 & 8 & 7 & 5 & 10 & 5 & 5 & 2\\
      \hline
    \end{tabular}}\label{tab:simul}
\begin{tabnote}
\footnotemark[$*$] Each entry counts systems for which a single confirmed solution meets the conditions in both the row and the column. The wind factor may vary among systems. $L$ is the donor luminosity in solar units at CE onset, and $\Delta t$ is the time from CE onset to collapse. We use 5.53 for the M31 comparison and 5.70 to test the higher limit obtained with a brightness-dependent extinction correction (subsection~\ref{sec:disc_lum}). The sample excludes BH4, BH18 and the three metal-poor systems.
\end{tabnote}
\end{table}

\subsubsection{Numbers of luminous cool supergiants in M31}
How often would we expect to see stars as luminous as the donors?
We now count single cool supergiants in M31, weighting each track by the time spent below 4500~K (subsection~\ref{sec:m31gaia}).
All red-supergiant donors in the 18 systems are cooler than 3900~K at CE onset, but stars can already meet the temperature cut during core helium burning.

At $Z=0.02$ and a constant star-formation rate, the models predict 16 cool supergiants above $\log(L/L_\odot)=5.53$ with standard winds and 26 with the winds halved, after normalisation to 117 stars above 5 (figure~\ref{fig:lum}, lower panel).
The excess is present even with standard winds.
The brightest secure member has $\log(L/L_\odot)=5.53\pm0.03$ after correction for a likely foreground blend \citep{McDonald2022}.
The only brighter candidate, at $5.75\pm0.11$, has uncertain membership.

The star-formation rate has declined over the past 500~Myr across much of the star-forming disc of M31 \citep{Wainer2026}.
As a sensitivity test, we weight the tracks by the star-formation history measured in the north-eastern disc by \citet{Lewis2015}.
The counts above 5.53 fall from 16 to 10 with standard winds and from 26 to 19 with the winds halved.

Most of the predicted luminous cool supergiants are still burning helium in their cores.
Across both remnant prescriptions, the donors in our red-supergiant sample first fill their Roche lobes after core helium burning, within 19~kyr of collapse.
At $Z=0.02$ with the winds halved and constant star formation, the expected number above 5.53 from these late stages alone is about 0.3, compared with 26 from all cool phases.
For $f_{\rm w}=0.4$--0.6 at $Z=0.008$--0.02 it is at most 0.6.
Thus most of the excess in the single-star models arises before the stage at which the donors in our sample enter the CE.

\subsection{The red-supergiant path in the DR4 sample}\label{sec:res_pop}
Would the population formed through the red-supergiant path resemble the binaries detected by \textit{Gaia}?
We assume this path for all 17 systems with periods above 100~d in the red-supergiant sample.
The excluded system, BH17, admits a donor within the M31 limit under both prescriptions.
With no minimum time to collapse, at least eleven of the 17 therefore require brighter donors for delayed explosions and at least three for complete collapse (table~\ref{tab:simul}).

We test for at least this many luminous donors and no measured BH mass below $6.03\,\Msun$.
The luminosity limit is common to both models but the required counts differ (table~\ref{tab:popkick}). We therefore compare the models directly using the mass criterion alone.

\subsubsection{Donor luminosity and BH mass}
More luminous donors tend to leave heavier BHs, so a limit on the luminosity also limits the BH mass.
Without kicks, the most massive BH left by a donor at or below the limit has $7.0\,\Msun$ in the delayed model and $10.0\,\Msun$ in complete collapse.
Raising the limit to 5.70 increases these masses to 11.7 and $12.5\,\Msun$, respectively.
The lightest BH in the no-kick complete-collapse grids has a true mass of $6.2\,\Msun$. Measurement errors can still place it below the observed minimum of $6.03\,\Msun$.

In the delayed model without kicks, the path populates the period range considered at every wind factor for $Z=0.008$ and 0.014, but only for $f_{\rm w}\le0.7$ at $Z=0.02$.
Across the companion masses considered, primaries of 21--$39\,\Msun$ leave BHs of 3--$15\,\Msun$.
Before weighting by detection volume, the fractions of donors above the limit are 0--24, 4--43 and 42--49 per cent for $\al=1$, 3 and 10, respectively.
With $\al=1$ many CEs with such donors leave periods below 100~d, whereas with $\al=10$ many of those with fainter donors leave periods above 5000~d.

Where donors above the limit occur, the single-star models predict 2--25 cool supergiants between the limit and the luminosity of the brightest donor.
Downweighting binaries with luminous donors to reflect the single candidate above the M31 limit (subsection~\ref{sec:m31gaia}) reduces their share to less than 10 per cent.

\subsubsection{Sensitivity to low-mass black holes}
For the 17 binaries of the population test plus BH5 and BH18, the median ratio of individually simulated to interpolated orbital detection volumes is 0.99 (16th--84th percentiles, 0.92--1.13). For this check we use map-based extinctions and individual parallax offsets.
For interpolation we cap the BH mass of BH18 at $15\,\Msun$.
These 19 systems all have measured BH masses above $6\,\Msun$. To assess sensitivity to lighter BHs, we include the candidate selection in the model volumes.
For a $1\,\Msun$ companion with $M_G=4.35$, we average the interpolated volumes uniformly in log period (100--2000~d), eccentricity ($e<0.7$) and log BH mass within each mass bin.
The mean detection volumes in the 3--4 and 4--$5\,\Msun$ bins are 0.55 and 0.94 times the mean for 7--$10\,\Msun$, respectively.
The means for 5--7 and 10--$15\,\Msun$ agree with the 7--$10\,\Msun$ mean to about 1 per cent.

\subsubsection{The two counts in the detected population}
We now apply the detection volumes to the models and predict counts per 17 detections (table~\ref{tab:popkick}).
We first consider delayed explosions without kicks or a minimum interval between CE onset and collapse.
With the original weights we expect at most 10.4 donors above the limit, and the probability of at least eleven reaches 0.48.
With the weights reduced to reflect the single candidate above the M31 limit ($n=1$), the maximum expected count falls to 1.3 and the maximum probability to $3\times10^{-9}$.

The same models predict many light BHs.
Mass errors can hide some of them, as illustrated by BH13 and BH23, which admit solutions with BH masses of 5.0 and $5.7\,\Msun$.
Even after allowing for these errors we expect 5.8--16.8 measured masses below the sample minimum of $6.03\,\Msun$ (BH13), and 11.3--16.8 with reduced weights for $n=1$.
Because fainter donors tend to leave lighter BHs, the two counts are correlated.
At the grid combination that maximises their joint probability with the original weights, the probability that the smallest measured mass is at least $6.03\,\Msun$ is $7.9\times10^{-4}$.
Given this outcome, the probability of at least eleven donors above the limit is 0.98.
Thus the absence of light BHs drives the small joint probability of $7.7\times10^{-4}$ in this case.
This maximum occurs at $\al=10$ at all three metallicities.
For $\al\le3$ the joint probability stays below $10^{-6}$.
We consider the contribution of Hertzsprung-gap donors to the same count of light BHs in subsection~\ref{sec:notcovered}.

We also test a stricter mass-function cut ($f_{\rm M}>3\,\Msun$), which all 17 systems pass, a mass-ratio distribution proportional to $q^{-1.5}$ (the best fit of \cite{Rowan2026} for 21 DR4 systems at a constant star-formation rate) and the metallicity scale of Andrae, Rix, and Chandra (\yearcite{Andrae2023}).
For the last test we change only the metallicities used in the interpolation, retaining the 17 systems and the requirement of at least eleven donors above the M31 limit.
Across these no-kick tests the maximum joint probability is $4\times10^{-4}$--$2.4\times10^{-3}$ with the original weights and below $3\times10^{-6}$ with either reduction.

\subsubsection{Natal kicks, collapse time and remnant mass}
For complete collapse from circular orbits, mass loss alone gives $e\simeq0.10$, well below the observed mean of 0.48 (range 0.04--0.90).
Fallback scaling gives no kick in this model.
With isotropic kicks of $30\,\kms$, the complete-collapse grids yielding the most detections at each metallicity predict a mean eccentricity of 0.50.
We use the original weights and impose no minimum time between CE onset and collapse.

For comparison we use the same kick speed, winds and $\al$ for delayed explosions.
At $Z=0.008$, 0.014 and 0.02 we take $f_{\rm w}=0.5$, 0.4 and 0.4, respectively, with $\al=10$ throughout.
Per 17 detections we expect 9.6 measured BH masses below $6.03\,\Msun$ for delayed explosions and 1.3 for complete collapse.
The probabilities of measuring none are $7.0\times10^{-7}$ and 0.25, respectively. At this kick speed the probability is higher for complete collapse in every matched combination of wind and CE parameters on the main grid.

For complete collapse we expect 4.2 donors above the M31 limit. Requiring at least three such donors as well gives a joint probability of 0.22 ($5\times10^{-4}$ for $n=1$).
These kicks nearly reproduce the observed mean eccentricity but fall short of the $42\,\kms$ required by BH22 in case~A (subsection~\ref{sec:orbreq}).

\noindent\textit{Maximising the joint probability.}
The grids yielding the most detections need not maximise the probability of the two counts.
We now vary the wind and CE parameters to maximise this probability on the main grid (table~\ref{tab:popkick}).
For complete collapse, all kick prescriptions tested predict fewer than four light BHs per 17 detections. The minimum for delayed explosions without kicks is 5.8.
Without kicks, the maximum joint probability for complete collapse is 0.95 for all three weightings. At this maximum all detected donors exceed the luminosity limit, so a uniform reduction cancels on normalisation.
These grids yield only about 1 per cent as many detections as the most productive grids.
Selecting the most productive no-kick grid separately for each remnant prescription at each metallicity gives joint probabilities of 0.27 for complete collapse and $4\times10^{-6}$ for delayed explosions with the original weights.
For complete collapse the value falls to 0.001 for $n=1$.

For complete collapse at $30\,\kms$ with the original weights, keeping the same winds but reducing $\al$ from 10 to 1 at all three metallicities raises the joint probability from 0.22 to its maximum of 0.943.
The mean eccentricity changes from 0.50 to 0.485, but the expected number of luminous donors rises from 4.2 to 17. The count test does not require a match to each orbit. Even allowing winds and kicks to vary among binaries, we find red-supergiant solutions with $\al\le1$ for only ten of these 17 systems (table~\ref{tab:simul}, excluding BH17).
At $20\,\kms$ the maximum is similarly high (0.947), again with all 17 donors above the limit, while the mean eccentricity is only 0.340.
For $50\,\kms$ and momentum-scaled kicks, the mean eccentricities at the 17 observed metallicities range from 0.59 to 0.72 and from 0.56 to 0.78, respectively.
Both ranges exceed the observed mean, yet the joint probabilities reach 0.92 and 0.56 because the test does not require agreement with that mean. These maxima predict 16.4 and 10.8 luminous donors per 17 detections, respectively.

For delayed explosions with the original weights and no minimum interval, a fixed speed of $50\,\kms$ or unscaled pulsar kicks leave at least 5.7 light BHs in expectation and a joint probability below $10^{-3}$ on the main grid.
Preferential disruption of binaries containing light BHs lowers the minimum expected count to 4.1 for momentum scaling and 2.4 for fallback scaling.
Fallback scaling gives a maximum joint probability of 0.073 at an expected 14.5 luminous donors per 17 detections.
Restricting $\al$ to 1 or 3 gives 0.062, and requiring a common pair $(f_{\rm w},\al)$ across metallicities on the main grid gives at most 0.031.
With the M31 reduction the minimum expected count of light BHs for fallback scaling is 10.7 for $n=1$ and 6.1 for $n=4.74$. For either reduction and no minimum time interval, the joint probability stays below $6\times10^{-4}$ for all kicks tested on the main grid.

\noindent\textit{Sensitivity of the delayed model.}
Adding $\al=0.3$ raises the maximum for unscaled kicks with the original weights to $3.4\times10^{-3}$. The mean eccentricity there is 0.95 and the detection yield is below 0.4 per cent of the highest no-kick yield at each metallicity.
The other maxima in table~\ref{tab:popkick} with the original weights change by less than 20 per cent.

Requiring at least 3~kyr from CE onset to collapse raises the maximum joint probabilities without kicks to 0.69 with the original weights and 0.43 for $n=1$.
Requiring one of the three available pairs $(f_{\rm w},\al)$ across metallicities reduces them to 0.20 and $1.5\times10^{-4}$.
At the maximum of 0.69 we expect a mean eccentricity of 0.25 and 16.6 luminous donors per 17 detections.
The 3~kyr cut retains only 7--22 per cent of the detections in the same grids across the three metallicities. Conditioning on 17 detections does not penalise this loss.
With the same time cut and original weights, fallback scaling gives a maximum of 0.61, a mean eccentricity of 0.49 and 16.3 luminous donors in expectation.

Finally, we set the detection volume to zero below a true BH mass of $5\,\Msun$, retaining the same mass errors and measured threshold of $6.03\,\Msun$.
For delayed explosions with the original weights and no minimum interval, removing these detections raises the maximum joint probability from $9\times10^{-4}$ to 0.033 for $50\,\kms$ kicks.
With fallback scaling it rises from 0.073 to 0.25.
For fallback scaling the maximum with this cut is $6\times10^{-5}$ for $n=1$ and 0.028 for $n=4.74$.

\noindent\textit{A common mass criterion.}
For a direct comparison, we ask how few luminous donors each model can predict while retaining a greater than 5 per cent chance that all 17 measured BH masses are at least $6.03\,\Msun$.
With the original weights, every delayed model meeting this criterion predicts at least 11.4 donors above the M31 limit per 17 detections.
This holds for every minimum interval and every kick tested, including fixed speeds of 10--$40\,\kms$, and for the test without sensitivity below $5\,\Msun$, in which we imposed no minimum interval.
With the standard selection, the minimum expected number of luminous donors falls to 10.2 for $n=4.74$ and 9.5 for $n=1$.
For complete collapse we return to the original weights and impose no minimum interval.
Among grid combinations predicting an average of three to five donors above the limit per 17 detections, the probability of measuring no light BHs reaches 0.64 without kicks and 0.54 with kicks of $30\,\kms$.

\begin{table*}
  \tbl{Expected counts and maximum joint probabilities for the 17 systems with periods above 100~d in the red-supergiant sample.\footnotemark[$*$] }{%
  \setlength{\tabcolsep}{4.2pt}\begin{tabular}{lccccccccc}
      \hline
       & \multicolumn{3}{c}{Original weights} & \multicolumn{3}{c}{Reduced weights ($n=1$)} & $n=4.74$ & & \\
      Kick & $N_{\rm light}$ & $N_{\rm above}$ & $P$ & $N_{\rm light}$ & $N_{\rm above}$ & $P$ & $P_{4.7}$ & $\langle e\rangle$ & $f_{\rm det}$\\
      \hline
      \multicolumn{10}{l}{Delayed explosions, $N_{\rm req}=11$}\\
none & 5.8--16.8 & 0.03--10.4 & $8\times10^{-4}$ & 11.3--16.8 & 0.001--1.3 & $<10^{-10}$ & $3\times10^{-7}$ & 0.51--0.90 & 1\\
$50\,\kms$ & 5.7--16.7 & 0.2--11.1 & $9\times10^{-4}$ & 13.2--16.8 & 0.02--1.4 & $<10^{-10}$ & $1\times10^{-7}$ & 0.56--0.89 & 0.22--3.68\\
unscaled & 6.2--16.8 & 0.1--10.5 & $4\times10^{-4}$ & 13.2--16.9 & 0.01--1.3 & $<10^{-10}$ & $4\times10^{-8}$ & 0.52--0.92 & 0.005--0.19\\
momentum & 4.1--16.6 & 0.4--12.8 & 0.01 & 11.9--16.8 & 0.04--2.2 & $<10^{-10}$ & $1\times10^{-5}$ & 0.53--0.88 & 0.09--1.03\\
fallback & 2.4--16.7 & 0.3--14.5 & 0.07 & 10.7--16.8 & 0.03--3.8 & $2\times10^{-8}$ & $6\times10^{-4}$ & 0.35--0.88 & 0.04--0.49\\
none, $\Delta t\ge1$~kyr & 2.2--4.3 & 10.0--14.1 & 0.09 & 5.6--8.6 & 2.6--4.2 & $1\times10^{-6}$ & 0.005 & 0.30--0.56 & 0--0.67\\
none, $\Delta t\ge3$~kyr & 0.4--2.8 & 12.0--16.6 & 0.69 & 0.8--4.9 & 5.6--14.6 & 0.43 & 0.56 & 0.19--0.54 & 0--0.54\\
      \hline
      \multicolumn{10}{l}{Complete collapse, $N_{\rm req}=3$}\\
none & 0.06--3.7 & 0.3--17 & 0.95 & 0.06--3.7 & 0.03--17 & 0.95 & 0.95 & 0.10 & 1\\
$50\,\kms$ & 0.09--3.8 & 0.1--16.4 & 0.92 & 0.1--3.8 & 0.01--12.1 & 0.88 & 0.90 & 0.58--0.73 & 0.15--18\\
unscaled & 1.0--3.9 & 0.06--6.6 & 0.36 & 1.5--3.9 & 0.005--0.5 & 0.004 & 0.10 & 0.55--0.94 & 0.001--1.76\\
momentum & 0.6--3.7 & 0.2--10.9 & 0.56 & 1.2--3.8 & 0.02--1.4 & 0.05 & 0.33 & 0.55--0.86 & 0.06--15\\
      \hline
    \end{tabular}}\label{tab:popkick}
\begin{tabnote}
\footnotemark[$*$] $N_{\rm light}$ and $N_{\rm above}$ are expected counts of measured BH masses below $6.03\,\Msun$ (the sample minimum) and of donors above $\log(L/L_\odot)=5.53$, respectively.
$N_{\rm req}$ is the minimum number of luminous donors required by the individual reconstructions for the indicated remnant prescription.
For the 17 observed metallicities, $P$ is the largest probability of zero such light BHs and at least $N_{\rm req}$ such donors.
We choose $(f_{\rm w},\al)$ independently at each of the three grid metallicities, with $\al=1$, 3 or 10.
Ranges span all combinations, and their endpoints need not coincide with the maximum of $P$.
We reduce the weights using the one candidate above the M31 limit ($n=1$) or the 95 per cent upper limit for one count ($n=4.74$ for $P_{4.7}$, subsection~\ref{sec:m31gaia}).

The last two columns give ranges over individual grids with the original weights.
$\langle e\rangle$ is the mean eccentricity of detected binaries (observed mean 0.48).
$f_{\rm det}$ is the detection yield divided by that of the same grid without kicks or a minimum time interval.
For this ratio we require at least 100 contributing binaries in the reference grid and retain zero yields in the numerator.
Neither quantity enters $P$.

Kicks are isotropic, with fixed speed or a Maxwellian distribution of one-dimensional dispersion $265\,\kms$, unscaled or multiplied by $1.4\,\Msun/M_{\rm BH}$ (momentum) or by one minus the fallback fraction (fallback).
The last prescription gives no kick for complete collapse.
Rows specifying $\Delta t$ impose a minimum interval from CE onset to collapse. We give none for complete collapse, for which intervals of 1 and 3~kyr leave red-supergiant solutions for only 14 and 12 of the 17 systems.
We use a $1\,\Msun$ companion, $M_G=4.35$, a uniform initial mass-ratio distribution and interpolated detection volumes.
\end{tabnote}
\end{table*}

\subsection{Formation without interaction}\label{sec:res_nonint}
Most of the binaries cannot avoid an interaction in our models.
Of the 23 binaries with measured metallicities we test 21, setting aside BH4 and BH17, whose orbits tides may have changed (subsection~\ref{sec:nonint}).
With standard winds and delayed remnants, only the three most metal-poor of them, BH3, BH5 and BH15, can avoid Roche-lobe overflow.
The present orbits are suited to this test: in all CE solutions of our main survey for these 21 binaries, which include tides, the period changes by less than 0.2 per cent and the eccentricity by less than $10^{-4}$ between the collapse and the comparison epoch.
We fix the period, eccentricity and companion mass at their measured central values and vary the BH mass within its adopted tolerance. The remnants are delayed unless stated otherwise.
The distance $D_{\rm req}$ neglects tides and wind accretion. In our binary models, which include both, the limit of overflow for circular orbits lies within 5 per cent of it for the 13 tracks we compared, so ratios $D_{\rm req}/D$ this close to unity are marginal.

\subsubsection{The wide disc sample}
Our wide disc sample comprises the 18 longer-period binaries of near-solar metallicity. Compared with the red-supergiant sample (subsection~\ref{sec:m31gaia}) it gains BH18, because this test needs no red-supergiant solution, and loses the short-period BH17.
With standard winds and delayed remnants, five of these systems fail on the BH mass: no single-star track matches that of BH11, BH14, BH18, BH19 or BH26.
Except for BH18, the heaviest BH occurs at the highest initial mass explored.
The other 13 fail on the orbit. The required pre-collapse periastron exceeds the present apastron on every matching track, so that no initial eccentricity or kick would help.
The minimum $D_{\rm req}/D$ ranges from 1.9 for BH24 to 36 for BH22.

Halving the winds gives matching BH masses for all 18 systems, but only BH24 passes the orbital test.
Its minimum $D_{\rm req}/D$ falls to 0.86, followed by 1.08 for BH23 and 1.26 for BH9.
BH24 gains from the orbit and not from a smaller star. On the two tracks minimising its ratio, the radius at the epoch setting $D_{\rm req}$ is 1290 and $1380\,R_\odot$ with standard and halved winds, respectively, but from then to the collapse the orbit widens by a factor of 2.5 in the first case and hardly at all in the second.
Even so, its collapse would not have been quiet in the sense of subsection~\ref{sec:orbreq}. On the seven matching tracks, all of which pass, the collapse removes 8.8--$10.1\,\Msun$ and the smallest kicks that leave the present orbit are 23--$24\,\kms$.

In the error test of subsection~\ref{sec:nonint}, BH24 passes in 53 of 4000 draws with standard winds, all at drawn BH masses below $6.5\,\Msun$, and in all 4000 with halved winds.
None of the other 17 passes in any draw at either wind strength.

The remnant model changes which systems pass, but never lets more than two of them do so. With the rapid model none of the 18 passes at either wind strength, although BH24 is marginal with halved winds ($D_{\rm req}/D=1.01$). With complete collapse a given BH mass selects a less massive progenitor: BH9 passes at both wind strengths (0.93 and 0.90) and BH7 with halved winds (0.93), while BH24 no longer has a matching track with halved winds.
All 22 tracks with which these three systems pass reproduce the present orbits without overflow when we evolve them as binaries.
For the other 15 wide disc binaries we find no detached solution in any of the six models. Overflow need not lead to a CE.

\subsubsection{The three metal-poor systems}
With standard winds, BH3 and BH5 pass in both stellar models and BH15 only in model L (table~\ref{tab:nonint}).
With halved winds BH15 in model M becomes marginal ($D_{\rm req}/D=1.01$ on the best of three matching tracks), and the fraction of successful draws rises from 5 to 16 per cent.
At both wind strengths all draws pass for BH3 in both models and for BH15 in model L.
For BH5, 95--100 per cent pass at the adopted metallicity.
At $[\mathrm{M/H}]=-0.42$, where the stellar fitting formulae also change (subsection~\ref{sec:wind}), the minimum ratios are 1.32 and 1.02 for standard and halved winds, with zero and 8 per cent of draws passing, respectively.

With standard winds, allowing eccentric pre-collapse orbits lowers the minimum kicks from 14--$23\,\kms$ to at most $5\,\kms$.
BH3 in model L needs no kick at all for $e_0\simeq0.57$--0.76.
For BH5 the minima of 3 and $5\,\kms$ in models L and M occur at BH masses of 19.9 and $16.7\,\Msun$, well above the measured central value of $12.8\,\Msun$; on the tracks closest to this value they are 25 and $19\,\kms$.

Which path is open with standard winds depends on the stellar model.
In model L, BH3 and BH15 can avoid overflow, as proposed for BH3 by \citet{Iorio2024}, with minimum kicks of zero and $5\,\kms$, respectively.
We find no CE solution for BH3 in this model, and a minimum $\al$ of 612 for BH15 (table~\ref{tab:al}).
In model M we find only CE solutions for BH15, with a minimum $\al$ of 6.3. BH3 admits both paths, with a minimum kick of $4\,\kms$ without overflow and a minimum $\al$ of 4.0 with a CE.
BH5 admits both paths in both models, with CE solutions at $\al<1$.

For BH15, \citet{Wagg2026} infer $[{\rm M/H}]=-1.62\pm0.11$, below the adopted value of $-1.22$.
We therefore tested four additional metallicities with standard winds.
BH15 meets the necessary condition for avoiding overflow at all five metallicities in model L and at none in model M.
We find a CE solution at only one of the four additional metallicities in model L, whereas in model M the minimum $\al$ remains between 6.1 and 6.5.

Pulsational pair instability, which we omit, could change the predicted BH mass in BH15. Our CE solutions give pre-collapse masses of 40--$43\,\Msun$.
The constant-mass helium-star models of \citet{Woosley2017} eject about 1--$5\,\Msun$ in pulses at 40--$44\,\Msun$.

\begin{table}
  \tbl{Avoiding Roche-lobe overflow in the three metal-poor systems with standard winds.\footnotemark[$*$] }{%
  \setlength{\tabcolsep}{4pt}\begin{tabular}{lcccc}
      \hline
      System & Model & $D_{\rm req}/D$ & $v_{\rm k,min}$ & $v_{\rm k,min}^{\rm circ}$\\
       & & & ($\kms$) & ($\kms$)\\
      \hline
BH3 & L & 0.05 & $<1$ & 17\\
BH3 & M & 0.21 & 4 & 17\\
BH5 & L & 0.14 & 3 & 23\\
BH5 & M & 0.18 & 5 & 22\\
BH15 & L & 0.45 & 5 & 14\\
BH15 & M & 2.19 & -- & --\\
      \hline
    \end{tabular}}\label{tab:nonint}
\begin{tabnote}
\footnotemark[$*$] We give the minimum $D_{\rm req}/D$ over tracks matching the BH mass.
$D_{\rm req}$ is the minimum pre-collapse periastron distance needed to avoid overflow and $D=a(1+e)$ is the present apastron distance evaluated with the BH mass of each track.
A ratio above unity rules out all matching tracks.
$v_{\rm k,min}$ and $v_{\rm k,min}^{\rm circ}$ are the smallest kicks found for variable pre-collapse eccentricity $e_0$ and for $e_0=0$, respectively.
The minima can occur on different tracks.
A dash indicates no solution for the indicated condition.
All entries use the delayed remnant masses.
Models L and M assume stronger and weaker convective overshooting, respectively (subsection~\ref{sec:code}).
\end{tabnote}
\end{table}

\subsection{Galactic kinematics}\label{sec:kin}
\subsubsection{Systemic velocities and space motions}\label{sec:space}
We obtain space motions for 12 of the 26 catalogue binaries (table~\ref{tab:orb}).
Eight have a systemic radial velocity in the DR4 orbital solution. We add BH8 with our \textit{Gaia} epoch estimate, and BH16, BH18 and BH22 with our fits to the FEROS velocities.

The eight binaries with a catalogued systemic velocity test the \textit{Gaia} epoch fits.
For all eight the fit favours $s=+1$ and the fitted velocity differs from the catalogue value by at most $3.3\,\kms$.
\citet{An2026}, who derived the same conversion of the times independently, recover the catalogued semi-amplitudes of these systems to within 2 per cent.
Of the five other binaries with \textit{Gaia} epoch velocities, four show orbital modulation. The 41 measured velocities of BH22 give $\gamma=37.8\pm3.5\,\kms$ ($p=0.001$ for orbital modulation).
BH16 gives $\gamma=84.0\pm4.8\,\kms$ ($p=0.001$), BH18 $-4.0\pm3.5\,\kms$ ($p=0.005$) and BH8 $-27.3\pm5.0\,\kms$ ($p=0.011$).
For the difference between the two signs the $p$-values are 0.001--0.037, the largest for BH8.
For BH14 we detect no orbital modulation ($p=0.46$). The uncertainty in $\gamma$ is about $30\,\kms$ for either sign, so we omit BH14 from the three-dimensional analysis.

The FEROS velocities favour the same signs as the \textit{Gaia} epoch velocities, $s=-1$ for BH16 and $s=+1$ for BH18 and BH22.
With the other sign the radial-velocity term of $\chi^2$ is 162--525 for four to nine measurements, against 2.5--9.2.
The fits give $\gamma=74.0\pm0.4\,\kms$ for BH16, $-3.4\pm1.6\,\kms$ for BH18 and $35.3\pm3.1\,\kms$ for BH22 (formal errors).
The same procedure recovers the catalogued systemic velocities of BH12 and BH15 within the errors.
The \textit{Gaia} and FEROS estimates agree within the errors for BH18 and BH22; for BH16 the \textit{Gaia} estimate is about $10\,\kms$ higher.

DR4 also lists systemic velocities from the cross-correlation functions for BH8, BH16 and BH18 \citep{Bashi2026}, $-33.5\pm6.8$, $70.9\pm5.8$ and $-3.4\pm7.8\,\kms$.
They agree within the errors with the values we adopt.
Our least secure systemic velocity is that of BH8, for which all 40 \textit{Gaia} epoch velocities are flagged as invalid.
Adopting either the systemic velocity of \citet{Bashi2026} for BH8 or the solution with the opposite sign changes the upper limits on a common recoil speed and a common kick speed in our fiducial disc model (subsection~\ref{sec:orbreq}) by at most $2\,\kms$.

Table~\ref{tab:orb} gives the Galactic orbits of the twelve systems.
Of the ten disc systems BH16 is the fastest and has the most eccentric Galactic orbit. Its speed relative to the local stellar rotation, $115\,\kms$, lies at the 98th percentile of its reference stars, and $e_{\rm G}=0.34$.
The other nine move at 17--$77\,\kms$, with $e_{\rm G}=0.02$--0.24.
The remaining two do not belong to the disc: BH3, at $544\,\kms$, rises 5.5~kpc above the plane, as expected for a member of the ED-2 stream \citep{Panuzzo2024},
and BH15, at $254\,\kms$ and with $e_{\rm G}=0.87$, moves on a nearly radial orbit with a median maximum height of 0.77~kpc above the plane over the past 1~Gyr, in agreement with \citet{Wagg2026}.
For BH1 and BH2, our local peculiar speeds agree with those of Nagarajan and El-Badry (\yearcite{Nagarajan2024}) to within about $2\,\kms$ (table~\ref{tab:orb}).

\begin{table}
  \tbl{Galactic orbits of the systems with a systemic velocity.\footnotemark[$*$] }{%
  \setlength{\tabcolsep}{2.4pt}\begin{tabular}{lccccccc}
      \hline
      System & $\gamma$ & $d$ & $z$ & $z_{\max}$ & $e_{\rm G}$ & $V_{\rm pec,local}$ & percentile\\
       & ($\kms$) & (kpc) & (kpc) & (kpc) & & ($\kms$) &\\
      \hline
BH1 & $48.4\pm0.6$ & 0.47 & $+0.17$ & 0.26 & 0.24 & 77 & 89\\
BH2 & $-4.3\pm0.6$ & 1.18 & $+0.08$ & 0.11 & 0.10 & 19 & 12\\
BH3 & $-357.0\pm0.6$ & 0.58 & $-0.01$ & 5.47 & 0.49 & 544 & 100\\
BH4 & $-6.5\pm2.3$ & 0.75 & $+0.19$ & 0.30 & 0.02 & 19 & 12\\
BH8\footnotemark[$\dag$] & $-27.3\pm5.0$ & 1.52 & $-0.24$ & 0.24 & 0.10 & 17 & 8\\
BH12 & $-5.6\pm0.7$ & 0.55 & $-0.14$ & 0.18 & 0.17 & 56 & 76\\
BH15 & $-81.7\pm1.1$ & 2.71 & $+0.13$ & 0.77 & 0.87 & 254 & 100\\
BH16\footnotemark[$\ddag$] & $74.0\pm0.7$ & 0.81 & $-0.17$ & 0.25 & 0.34 & 115 & 98\\
BH17 & $6.7\pm14.1$ & 0.78 & $+0.03$ & 0.04 & 0.07 & 22 & 17\\
BH18\footnotemark[$\ddag$] & $-3.4\pm1.7$ & 1.11 & $-0.63$ & 0.71 & 0.18 & 51 & 54\\
BH22\footnotemark[$\ddag$] & $35.3\pm3.1$ & 0.96 & $-0.18$ & 0.28 & 0.08 & 20 & 17\\
BH26 & $41.7\pm1.0$ & 0.30 & $-0.10$ & 0.43 & 0.22 & 76 & 88\\
      \hline
    \end{tabular}}\label{tab:orb}
\begin{tabnote}
\footnotemark[$*$] $\gamma$: systemic velocity; $d$: distance; $z$: present height above the plane; $z_{\max}$ and $e_{\rm G}$: largest height and eccentricity of the Galactic orbit over the past 1~Gyr (medians). The uncertainties in $\gamma$ are those used in the Galactic orbit calculations and include a systematic term of $0.6\,\kms$ added in quadrature.
Last two columns: present speed relative to the local stellar rotation (the median azimuthal velocity of the reference stars with radial velocities), as defined by Nagarajan and El-Badry (\yearcite{Nagarajan2024}), and its percentile among these stars. \\
\footnotemark[$\dag$] Systemic velocity determined in this work from the DR4 epoch radial velocities. \\
\footnotemark[$\ddag$] Systemic velocity determined in this work from the ground-based velocities of \citet{Mazeh2026} and the astrometric orbit; the DR4 epoch radial velocities give $84.0\pm4.8$, $-4.0\pm3.5$ and $37.8\pm3.5\,\kms$ (errors of the fits alone).
\end{tabnote}
\end{table}

\subsubsection{The whole sample against the reference stars}
\begin{figure*}
 \begin{center}
  \includegraphics[width=105mm]{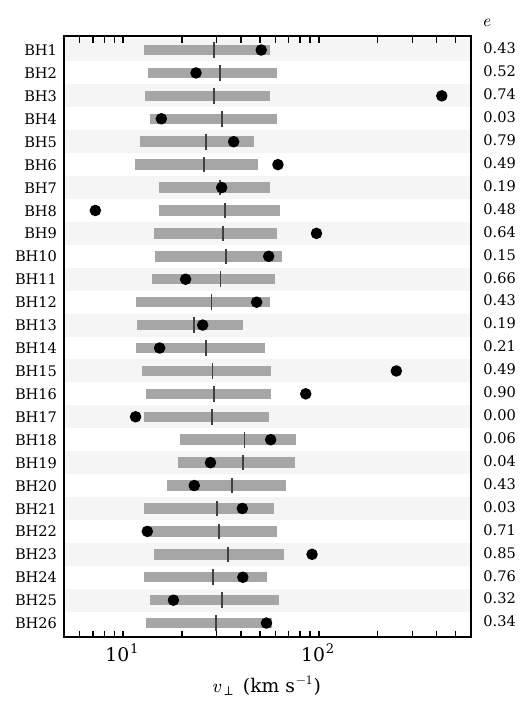}
 \end{center}
\caption{Peculiar velocity perpendicular to the line of sight, $v_\perp$, of each system (circles) and of the reference stars within 0.5~kpc of it (grey bars: 16th to 84th percentiles; vertical marks: medians). Eccentricities are given on the right.
 \par\noindent{Alt text: Horizontal dot plot on a logarithmic velocity axis, one row per system, each with a black circle and a grey bar; the circles of BH3 and BH15 lie far to the right.}
}\label{fig:kin}
\end{figure*}

We compare the transverse peculiar speeds of all 26 systems with those of nearby stars (table~\ref{tab:kick} and figure~\ref{fig:kin}).
BH3 has a higher $v_\perp$ than every one of its reference stars.
BH15 has a higher $v_\perp$ than 99.9 per cent of its reference stars.
Their large peculiar speeds are consistent with halo membership.
For the other 24 systems the mean rank $r_\perp$ is 0.54 (expected 0.50, one-sided $p=0.24$).
Four lie above the 90th percentile, compared with 2.4 expected.

For 20 of these systems, all but BH5, BH6, BH10 and BH21, we have at least 100 reference stars matched in colour, absolute magnitude and metallicity. Their mean rank is 0.50 both before and after matching, and no rank changes by more than 0.16.
In the three-dimensional comparison BH16 remains at the 98th percentile.

\subsubsection{Kicks allowed by the orbits and by the Galactic motions}\label{sec:orbreq}
We first ask how far a quiet collapse can explain the orbits, and then how strong a kick the Galactic motions allow.

\begin{figure*}
 \begin{center}
  \includegraphics[width=168mm]{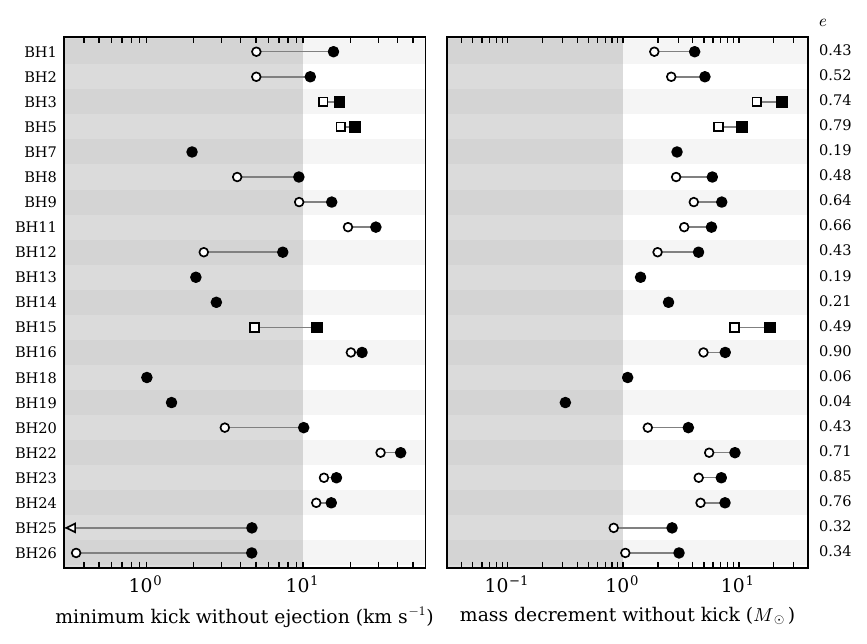}
 \end{center}
\caption{What the orbit of each system requires of the collapse. Left: smallest kick if the collapse removes only the difference between baryonic and gravitational mass, $M_{\rm BH}/9$; right: mass decrement required without a kick. Filled symbols: circular orbit before the collapse; open symbols: pre-collapse eccentricity fixed at 0.2 (for $e>0.25$; triangle: below the range shown); squares: the three metal-poor systems, which need not have interacted. Shaded: 68 per cent limits for VFTS~243 \citep{VignaGomez2024}. The counts in the text cannot be read from this figure, because they minimise the kick over mass decrements up to $1\,\Msun$ and over pre-collapse eccentricities up to a given limit. Eccentricities are given on the right.
 \par\noindent{Alt text: Two side-by-side panels of horizontal dot plots on logarithmic axes, one row per system, with filled and open symbols and a shaded band at the left of each panel. Fixing the pre-collapse eccentricity at 0.2 lowers many of the minimum kicks, but BH22 still lies beyond the shaded band.}
}\label{fig:quiet}
\end{figure*}

Table~\ref{tab:kick} lists the kicks and centre-of-mass recoils that each orbit allows.
For a circular pre-collapse orbit in case~A, with no matter ejected and $\Delta M=M_{\rm BH}/9$ from neutrino losses, the minimum kicks are 1--$42\,\kms$, with a median of $11\,\kms$ for the 21 systems. The largest are those of BH22 ($42\,\kms$), BH11 (29), BH16 (24) and BH5 (21).
With the masses of our formation solutions (case B), in which the gravitating mass decreases by 1.5--$4.1\,\Msun$ in total (ejected matter and the mass carried off by neutrinos together), the minima are similar, 1--$40\,\kms$.
Without a kick, a circular orbit can acquire a large eccentricity only through substantial mass loss (figure~\ref{fig:quiet}, right). The eleven wide disc binaries with $e\ge0.4$ require $\Delta M=3.7$--$9.3\,\Msun$, or 0.47--1.0 times the BH mass. In ten of them this exceeds even the largest decrement of any case B solution, $4.1\,\Msun$. BH20 needs $3.7\,\Msun$, slightly more than the $3.50\,\Msun$ lost in its own case B solution.

\begin{figure*}
 \begin{center}
  \includegraphics[width=150mm]{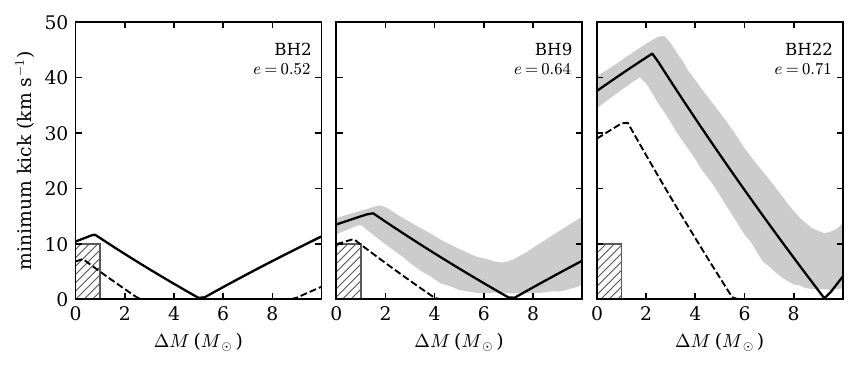}
 \end{center}
\caption{Smallest kick that produces the present orbit against the mass decrement at the collapse, for BH2 and BH9, near the limits of a quiet collapse, and BH22, farthest from them. Solid lines: circular orbit before the collapse, with grey bands for the errors in eccentricity and BH mass (16th to 84th percentiles; hidden by the line for BH2); dashed lines: pre-collapse eccentricity fixed at 0.2. At the peak of each solid line the smallest kick changes from slowing the motion at apastron to speeding it up at periastron. Hatched rectangle: the separate 68 per cent upper limits on kick and decrement for VFTS~243 \citep{VignaGomez2024}, drawn for comparison.
 \par\noindent{Alt text: Three panels of line plots, each with a solid curve, a dashed curve and a hatched rectangle at the lower left. Grey bands surround the solid curves of BH9 and BH22. In the panel of BH22 the dashed curve stays outside the rectangle.}
}\label{fig:kickdm}
\end{figure*}

The minimum kick need not decrease as more mass is lost (figure~\ref{fig:kickdm}).
For BH22 we now vary $\Delta M$ freely, keeping the pre-collapse orbit circular. In this test, increasing the mass decrement from zero to $1\,\Msun$ raises the minimum kick from 37.6 to $40.7\,\kms$.
In both cases the smallest kick slows the relative motion at apastron of the observed orbit. A larger pre-collapse mass implies a higher circular speed there.
For $2.3\lesssim\Delta M/\Msun<9.3$ the minimum kick speeds up the motion at periastron. It vanishes at $\Delta M=eM'\simeq9.3\,\Msun$ and then reverses direction.

We now apply the VFTS~243 benchmark of subsection~\ref{sec:kick} to the 18 wide disc binaries.
With the catalogue values, a collapse with $v_{\rm k}\le10\,\kms$ and $\Delta M\le1\,\Msun$ cannot produce the orbits of eight of them (BH1, 2, 9, 11, 16, 22, 23 and 24) from a circular orbit.
Five of the eight (BH11, 16, 22, 23 and 24) remain outside the benchmark for pre-collapse eccentricities up to 0.2, and four, without BH24, up to 0.3.
For $\Delta M\le1\,\Msun$, the minimum kicks span 10.4--$38\,\kms$ for the eight systems under the circular-orbit assumption. Allowing $e_0\le0.2$ gives minima of 11--$29\,\kms$ for the five still outside the benchmark. BH22 sets both upper ends. Requiring $\Delta M\ge M_{\rm BH}/9$ as well would increase both counts (table~\ref{tab:kick}, notes).

Of these eight systems only BH9 and BH24 could have avoided Roche-lobe overflow, for some combinations of winds and remnant model (subsection~\ref{sec:res_nonint}).
Their collapses would not have been quiet in that case either, with minimum kicks of about 16 and $23\,\kms$, respectively.

The other ten wide disc binaries are compatible with a quiet collapse, but their orbits also allow stronger kicks.
In case A a common kick speed of 42--$94\,\kms$ can reproduce all 18 orbits if the direction and separation at collapse vary among systems, so the orbits alone do not show that the collapses differed.
The orbit also bounds the kick from above, because a much faster kick cannot leave the binary on the observed orbit; in case A the maxima are 94--$466\,\kms$.

In our fiducial disc model, the Galactic motions alone give a 95 per cent upper credible limit of $45\,\kms$ on a common centre-of-mass recoil speed for the 18 wide disc binaries (subsection~\ref{sec:galkin}).
We then assume a common natal kick speed and adopt a uniform prior over the 42--$94\,\kms$ allowed by all 18 orbits in case~A. The 95 per cent upper credible limit on this kick speed is about $60\,\kms$.
Using a single cold disc component with initial radial and vertical dispersions of 18 and $8\,\kms$ at $R_0$ raises the recoil and kick limits to 62 and $68\,\kms$, respectively.

The fiducial recoil limit changes by at most $1\,\kms$ when we vary the disc scale length to 2.0 or 3.6~kpc, restrict the time since collapse to at most 3~Gyr or match the reference stars in colour, absolute magnitude and metallicity where at least 100 matches have radial velocities (16 binaries).
The zero-recoil model reproduces the velocity density of the reference stars at the observed velocity to within 15 per cent for 12 binaries, and gives densities 20--42 per cent lower for the other six. Increasing the radial scale length of the velocity dispersions from 8 to 14~kpc reduces the largest difference to 27 per cent and gives a recoil limit of $44\,\kms$.

\begin{table*}
  \tbl{Kicks and centre-of-mass recoils required by the orbits, and the observed Galactic motions.\footnotemark[$*$] }{%
  \begin{tabular}{lcccccccccccc}
      \hline
      System & $l$ & $b$ & $z$ & $e$ & $v_{\rm k,min}^{\rm A}$ & $v_{\rm k,min}^{\rm B}$ & $v_{\rm k,max}$ & $V_{\rm sys}^{\rm orb}$ & $v_\perp$ & $v_{\perp,\rm ref}$ & $r_\perp$ & $v_{\rm pec}$\\
       & (deg) & (deg) & (kpc) & & ($\kms$) & ($\kms$) & ($\kms$) & ($\kms$) & ($\kms$) & ($\kms$) & & ($\kms$)\\
      \hline
BH1 & 22.6 & $+18.0$ & $+0.17$ & 0.43 & 16 & 4 & 237 & 13--215 & 51 & 29 & 0.79 & 79\\
BH2 & 310.4 & $+2.8$ & $+0.08$ & 0.52 & 11 & 5 & 138 & 9--125 & 24 & 31 & 0.36 & 26\\
BH3 & 51.7 & $-3.5$ & $-0.01$ & 0.74 & 17 & 17 & 191 & 17--187 & 425 & 29 & 1.00 & 550\\
BH4\footnotemark[$\ddag$] & 307.4 & $+13.0$ & $+0.19$ & 0.03 & -- & -- & -- & -- & 16 & 32 & 0.20 & 16\\
BH5 & 154.5 & $+12.8$ & $+0.34$ & 0.79 & 21 & 22 & 251 & 20--238 & 37 & 27 & 0.71 & --\\
BH6\footnotemark[$\dag$] & 144.2 & $+13.5$ & $+0.21$ & 0.49 & -- & -- & -- & -- & 62 & 26 & 0.91 & --\\
BH7 & 142.7 & $+21.8$ & $+0.81$ & 0.19 & 2 & 2 & 103 & 1--96 & 32 & 31 & 0.51 & --\\
BH8 & 72.0 & $-9.7$ & $-0.24$ & 0.48 & 9 & 7 & 126 & 8--113 & 7 & 33 & 0.04 & 24\\
BH9 & 89.5 & $-6.2$ & $-0.27$ & 0.64 & 15 & 17 & 168 & 14--155 & 97 & 32 & 0.97 & --\\
BH10\footnotemark[$\dag$] & 71.0 & $+4.6$ & $+0.20$ & 0.15 & -- & -- & -- & -- & 55 & 34 & 0.77 & --\\
BH11 & 77.7 & $+7.8$ & $+0.18$ & 0.66 & 29 & 14 & 322 & 27--289 & 21 & 31 & 0.29 & --\\
BH12 & 236.2 & $-17.1$ & $-0.14$ & 0.43 & 7 & 3 & 114 & 6--102 & 48 & 28 & 0.77 & 57\\
BH13 & 175.5 & $+3.5$ & $+0.15$ & 0.19 & 2 & 5 & 94 & 1--77 & 25 & 23 & 0.57 & --\\
BH14 & 18.7 & $-3.0$ & $-0.07$ & 0.21 & 3 & 2 & 109 & 2--91 & 15 & 27 & 0.24 & --\\
BH15 & 11.9 & $+2.3$ & $+0.13$ & 0.49 & 12 & 12 & 166 & 12--162 & 249 & 29 & 1.00 & 264\\
BH16 & 39.8 & $-13.7$ & $-0.17$ & 0.90 & 24 & 24 & 342 & 21--307 & 86 & 29 & 0.96 & 115\\
BH17\footnotemark[$\ddag$] & 40.1 & $+0.7$ & $+0.03$ & 0.00 & -- & -- & -- & -- & 12 & 28 & 0.14 & 17\\
BH18 & 304.4 & $-36.1$ & $-0.63$ & 0.06 & 1 & 1 & 97 & 1--92 & 57 & 42 & 0.69 & 57\\
BH19 & 285.1 & $-33.1$ & $-0.64$ & 0.04 & 1 & 11 & 105 & 2--94 & 28 & 41 & 0.30 & --\\
BH20 & 255.6 & $-29.1$ & $-0.56$ & 0.43 & 10 & 2 & 155 & 9--142 & 23 & 36 & 0.27 & --\\
BH21\footnotemark[$\dag$] & 250.0 & $-70.8$ & $-0.17$ & 0.03 & -- & -- & -- & -- & 41 & 30 & 0.66 & --\\
BH22 & 271.3 & $-12.3$ & $-0.18$ & 0.71 & 42 & 40 & 466 & 39--435 & 13 & 31 & 0.15 & 25\\
BH23 & 293.0 & $+12.4$ & $+0.31$ & 0.85 & 16 & 8 & 208 & 15--188 & 92 & 34 & 0.94 & --\\
BH24 & 243.7 & $-3.7$ & $-0.08$ & 0.76 & 15 & 16 & 173 & 14--159 & 41 & 29 & 0.70 & --\\
BH25 & 301.8 & $-8.9$ & $-0.20$ & 0.32 & 5 & 2 & 103 & 4--92 & 18 & 32 & 0.24 & --\\
BH26 & 35.8 & $-25.1$ & $-0.10$ & 0.34 & 5 & 2 & 96 & 4--87 & 54 & 30 & 0.81 & 74\\
      \hline
    \end{tabular}}\label{tab:kick}
\begin{tabnote}
\footnotemark[$*$] $l$, $b$, $z$: Galactic coordinates and height above the plane; $e$: orbital eccentricity.
$v_{\rm k,min}$ is the smallest kick from a circular orbit. Case A assumes no matter escapes and $\Delta M=M_{\rm BH}/9$ from neutrino losses. Case B uses the masses of the minimum-$\al$ solution with standard winds where possible and otherwise at the best wind factor (table~\ref{tab:appkick}).
$v_{\rm k,max}$: largest kick (case A) for which the binary remains bound on the observed orbit, the ends of the range of separations at the collapse included.
$V_{\rm sys}^{\rm orb}$: range of centre-of-mass recoil speeds allowed by the orbit (case A).
$v_\perp$: observed peculiar velocity perpendicular to the line of sight; $v_{\perp,\rm ref}$: median of the reference stars within 0.5~kpc; $r_\perp$: fraction of reference stars with smaller $v_\perp$.
$v_{\rm pec}$: present three-dimensional peculiar speed relative to circular motion at the position of the system, for the systems with a systemic radial velocity (table~\ref{tab:orb} gives that relative to the local stellar rotation, $V_{\rm pec,local}$). \\
\footnotemark[$\dag$] The companion is a hot subdwarf or a white dwarf. Mass loss after the collapse may have changed the orbit, so no orbital requirement is given. \\
\footnotemark[$\ddag$] Short period (1.9 and 21.6~d); tides may have changed the orbit since the collapse, so no orbital requirement is given. \\
The quiet-collapse counts use catalogue values and allow $\Delta M\le1\,\Msun$ and $v_{\rm k}\le10\,\kms$ (subsection~\ref{sec:orbreq}).
Imposing the additional model assumption $\Delta M\ge M_{\rm BH}/9$ excludes all BHs above $9\,\Msun$. It raises the count outside the limits from eight to 13 for circular orbits (adding BH7, 8, 12, 14 and 18) and from five to 11 for $e_0\le0.2$.
For pre-collapse eccentricities up to 0.2, the minimum kick for BH9 is $9.87\,\kms$ with the catalogue elements and $10.04\,\kms$ with the DR4 two-body elements at the same masses. This increases the count from five to six.
For a circular pre-collapse orbit, BH20 needs $10.06\,\kms$ in case A, as in figure~\ref{fig:quiet} (left), but $9.56\,\kms$ with the decrement free.
In the counts of the text, the four combinations of $\pm1\sigma$ in eccentricity and BH mass move only BH20 (7.8--$11.4\,\kms$) across the limit for a circular pre-collapse orbit and only BH9 (6.6--$11.8\,\kms$) for pre-collapse eccentricities up to 0.2. For eccentricities up to 0.3 they move BH11 (6.8--$17.7\,\kms$), BH23 (9.0--$12.7\,\kms$) and BH24 (8.0--$10.1\,\kms$).
BH5, to which the limits would also deny a circular origin ($19\,\kms$), need not have interacted and is not counted.
\end{tabnote}
\end{table*}

\section{Discussion}\label{sec:discussion}
\subsection{Which systems are hard to form through a CE?}
We first consider delayed explosions. BH1 and BH2 have similar component masses, yet BH2 requires a larger $\al$.
Its orbit is more eccentric ($e=0.52$ versus 0.43), but its longer period places periastron three times farther out ($513\,R_\odot$ versus $165\,R_\odot$).
The smallest $\al$ for each system occurs at $f_{\rm w}=0.6$ (table~\ref{tab:appsol}).
In these solutions the donors fill their Roche lobes at nearly the same radius.
The code places CE onset and collapse in the same time step, and we assume that the envelope is ejected first.
The periastron distance then sets a lower bound on the separation left by the CE [equation~(\ref{eq:kicksep})].
From a separation at contact of about $3400\,R_\odot$ in both systems, the orbit shrinks to $170\,R_\odot$ in BH1 and $526\,R_\odot$ in BH2.
BH2 thus releases only 30 per cent as much orbital energy as BH1 and has a heavier envelope to eject [equations~(\ref{eq:ce}) and (\ref{eq:al})].
Its minimum $\al$ is 1.36, compared with 0.30 for BH1.

The five wide disc binaries with $e\le0.21$ illustrate two difficulties with standard winds.
In our initial search, interacting binaries leave BHs too light for BH14, BH18 and BH19 (subsection~\ref{sec:std}).
For BH7 and BH13 we can match the masses and orbits, but the minimum values of $\al$ are 52 and 26, respectively.
Even with the full ionisation energy, the fit to $\lambda$ for these two donors gives $\alpha\simeq32$ and 15, respectively (subsection~\ref{sec:alpha}).

\subsection{Winds of cool supergiants near solar metallicity}\label{sec:disc_wind}
Weaker winds can leave less envelope to eject because they allow a less massive star to form a BH of the required mass.
Consider the two solutions for BH2 in table~\ref{tab:appsol}.
At its metallicity, a single star of $32\,\Msun$ with standard winds leaves a BH of only $6\,\Msun$.
In the standard-wind solution, an $87\,\Msun$ primary fills its Roche lobe during core helium burning with $34\,\Msun$ of envelope.
At $f_{\rm w}=0.6$, a $32\,\Msun$ primary first fills its Roche lobe after core helium burning with only $2\,\Msun$ of envelope.
The two cool donors have similar radii at contact. Both reach collapse at about $12.4\,\Msun$ and leave BHs of about $9.1\,\Msun$, within our adopted 3 per cent tolerance.

The same change in donor stage lowers the minima of all eight systems with standard-wind values of $\al=24$--52 (subsection~\ref{sec:wind}).
At the wind factor that minimises $\al$ for each system, donors still burning helium in their cores require at least the standard-wind value in all eight cases.
The wind strength at which the later interaction first becomes possible differs among binaries. For delayed explosions, no single wind factor tested across the sample brings more than six of the 20 binaries of near-solar metallicity below $\al=1$ (table~\ref{tab:fw}).

In our tests the winds that open this branch are those of cool hydrogen-rich stars, below $12\,500$~K.
Weakening them alone gives red-supergiant solutions for ten of the eleven systems tested, all but BH18. In the four of these where we tried it, halving only the winds of hotter hydrogen-rich stars or only those of helium stars gives none (subsection~\ref{sec:wind}).

A lower metallicity can also allow a CE solution. Its effect on the required $\al$ depends on the wind strength.
With standard winds, the highest metallicities giving a CE solution lie 0.05--0.19~dex below the catalogue values for BH8, BH11, BH22 and BH26, and 0.30--0.40~dex below them for BH14, BH18 and BH19 (table~\ref{tab:thr}).
The smaller shifts are comparable to the offset and scatter of the XP metallicities (subsection~\ref{sec:sample}).
The alternative metallicities leave BH8 and BH18 without a standard-wind solution, and BH14 has no alternative estimate.
For BH19 the lower metallicity allows a solution with standard winds, but it requires $\al=35$.
At $f_{\rm w}=0.5$ the same change in metallicity raises the minimum $\al$ from 0.81 to 8.5 (table~\ref{tab:appaltz}).
BH8, BH14, BH18 and BH19 are therefore priorities for high-resolution abundance measurements.

How well do observations constrain the winds of our proposed donors?
For stars of initial mass 9--$25\,\Msun$, quiescent red-supergiant winds appear to remove little of the hydrogen envelope \citep{Beasor2020,Beasor2023}.
For delayed explosions, the progenitors in our minimum-$\al$ red-supergiant solutions are more massive, at 26--$37\,\Msun$ initially.
For red supergiants in the Large Magellanic Cloud, \citet{Antoniadis2024} find closer agreement with the rates of de Jager, Nieuwenhuijzen, and van der Hucht (\yearcite{deJager1988}) above $\log(L/L_\odot)\simeq4.8$ than at lower luminosities.
A comparison across galaxies shows little evidence for a strong metallicity dependence \citep{Antoniadis2025}, whereas our standard rates for luminous cool stars scale with $Z^{1/2}$ (subsection~\ref{sec:code}).
The largest $f_{\rm w}$ that yields a red-supergiant solution tends to decrease with $Z$ (subsection~\ref{sec:wind}), but this trend depends on the metallicity scaling built into the standard rates.
The factors of 0.4--0.95 in our minimum-$\al$ solutions apply at all stages above $4000\,L_\odot$, so red-supergiant winds alone cannot calibrate them.
The donor luminosities, $\log(L/L_\odot)=5.52$--5.84, provide a separate observational test.

\subsection{The luminosities of red-supergiant donors}\label{sec:disc_lum}
The brightest secure red supergiant in M31 has $\log(L/L_\odot)=5.53\pm0.03$.
In the delayed model, only BH13 has a donor below this luminosity if we take the solution of smallest $\al$ for each system.
Allowing a larger $\al$ brings six more systems within the limit. For the remaining eleven, every red-supergiant solution requires a brighter donor (figure~\ref{fig:lum}).

BH1 and BH2 illustrate how the remnant mass affects this comparison.
In the delayed model their faintest donors have $\log(L/L_\odot)=5.59$ and 5.60, respectively.
Complete collapse allows a less massive core to produce the required BH mass, and both systems then have solutions below 5.53.
Among these solutions the minimum $\al$ is 0.57 for BH1 and 2.35 for BH2.
In the two solutions giving these minima, CE onset and collapse occur in the same time step.
Requiring at least 1~kyr between the two events raises the minima to 5.2 and 8.8, respectively.
Meeting the luminosity limit therefore does not ensure that the envelope can be ejected.

The upper luminosity itself depends on how one accounts for extinction.
McDonald, Davies, and Beasor (\yearcite{McDonald2022}) include the infrared light re-emitted by dust and identify blends among the brightest candidates.
The brightness-dependent extinction correction of \citet{Neugent2020} gives an upper luminosity near 5.7 \citep{McDonald2022}, but the same group now considers that correction unlikely to be right \citep{Massey2023}.
With a constant extinction and revised membership, they find an upper luminosity near 5.4 in M31 and M33, similar to that in the Magellanic Clouds at lower metallicity \citep{Davies2018}.
If we lower the threshold to 5.40, eleven systems have a donor below it in complete collapse but none does in the delayed model.
If we raise it to 5.70, every system except BH7 has one in both remnant models.
Requiring $\al\le1$ in the same solution then leaves eleven systems in the delayed model and ten in complete collapse (table~\ref{tab:simul}).

Even at 5.70 the single-star models predict too many luminous cool supergiants, and weaker winds enlarge the excess.
At $Z=0.02$ with constant star formation, we expect 7 stars above 5.70 per 117 above 5 with standard winds and 13 with the winds halved, compared with at most one in the M31 sample.
Other evolutionary tracks show a similar excess \citep{Davies2018,McDonald2022}.
In our models almost all of it arises before the donors would enter a CE.
Of the 26 stars predicted above 5.53 with the winds halved, only 0.3 come from stages after core helium exhaustion (subsection~\ref{sec:res_lum}).
Our donors first fill their Roche lobes during these late stages.
By then the donors in the minimum-$\al$ solutions of the delayed model have already spent 0.6--0.8~Myr below 4500~K.
While still burning helium in their cores, thirteen of the 18 exceeded the limit for 0.04--0.60~Myr of that time.
A late CE cannot shorten this earlier cool phase.
Since we expect fewer than one star above the limit in the later stages, one might apply the limit to the earlier phase alone.
If we search all solutions with the limit applied in this way, ten of the 18 systems still have no suitable donor for delayed explosions, compared with eleven at CE onset, and the same three have none for complete collapse.

The number of luminous cool supergiants depends on both the rate at which stars enter this phase and the time they spend in it.
If fewer stars reach the radii required for a CE, the contribution of this path may fall, as illustrated in subsection~\ref{sec:res_pop}.
A shorter cool phase could instead preserve the path if the stars expand late enough.
Published tracks leave this open.
In the Galactic-metallicity models of \citet{Sabhahit2021} with enhanced envelope mixing, stars of 30--$37.5\,\Msun$ spend at most about 5 per cent of core helium burning below 4800~K.
With strong core overshooting they turn blueward during this stage, whereas with weak overshooting they are still expanding when helium is exhausted and the tracks end.
In a separate grid, \citet{Klencki2020} find that first Roche-lobe overflow near or after core helium exhaustion is rare at metallicities of about one-fifth solar and above.
Models that reproduce the M31 counts should therefore be followed to collapse. Do the stars first fill their Roche lobes after core helium burning, and are their envelopes then light enough to eject?
The scarcity of low-mass BHs provides a separate test of the remnant model, which does not rest on the luminosity limit (subsection~\ref{sec:disc_rem}).

\subsection{Remnant masses and the scarcity of low-mass black holes}\label{sec:disc_rem}
Can the same model produce the heaviest BHs near solar metallicity and account for the absence of light BHs?
Each binary shows that a BH of its mass can form at the metallicity of its companion, a test of stellar evolution proposed before the first \textit{Gaia} BH discovery \citep{Kinugawa2018}.
Our initial search with standard winds and delayed explosions misses the required BH mass for seven systems (subsection~\ref{sec:std}).
Three of them, BH14, BH18 and BH19, also challenge single-star models with strong winds \citep{Chattopadhyay2026}.

Both winds and mass loss at collapse affect the BH mass \citep{MarinPina2026,Olejak2026}.
In the delayed model at $Z=0.02$, halving the winds of single stars of 30--$40\,\Msun$ raises their BH masses from 4.5--5.5 to 9--$13\,\Msun$.
Stripping in binaries can reduce the final core mass \citep{Kinugawa2024}.
In complete collapse the BH retains 90 per cent of the stripped star's pre-collapse mass, so a lighter core can suffice.

None of the 17 long-period binaries in the red-supergiant sample has a measured BH mass below $6.03\,\Msun$.
The joint probabilities in table~\ref{tab:popkick} cannot rank the two prescriptions directly. They require at least eleven luminous donors for delayed explosions and only three for complete collapse.
We can instead compare the number of luminous donors needed to explain the absence of light BHs (subsection~\ref{sec:res_pop}).

With the original weights, every delayed model with a greater than 5 per cent chance of measuring no light BHs predicts at least 11.4 luminous donors on average per 17 detections.
For complete collapse we allow the wind and CE parameters to vary across the grid and impose no minimum time interval.
Even among models predicting only three to five luminous donors on average, the probability of measuring no light BHs can exceed 50 per cent, both without kicks and with $30\,\kms$ kicks.

Kicks can preferentially disrupt binaries containing light BHs \citep{Fishbach2025,Shui2026}.
In the delayed model this favours the survivors with luminous donors, so reducing their weights increases the fraction of light BHs.
Two other effects could reduce this fraction.
The DR4 search favoured massive unseen companions \citep{Mazeh2026}. Recovery varies little over 5--$40\,\Msun$ for systems like the astrometric binaries \citep{Shariat2026}, but the sensitivity at lower masses is uncertain \citep{Chattopadhyay2026}.
Even with no sensitivity below $5\,\Msun$, fallback-scaled kicks give a maximum joint probability below 0.03 for either set of reduced weights.
Alternatively, requiring 3~kyr between CE onset and collapse removes many light BHs.
With fallback scaling, the original selection and the original weights, the population maximising the joint probability then reproduces the mean eccentricity closely (0.49), but predicts 16.3 luminous donors per 17 detections.

Delayed explosions thus require many luminous donors to account for the scarcity of light BHs. Complete collapse eases this constraint but requires kicks even at full fallback if the CE left circular orbits (subsection~\ref{sec:orbreq}).

Even if a population reproduces the BH masses, can the companions eject the envelopes?
For the 18 binaries in the red-supergiant sample we again impose no minimum time from CE onset to collapse. With complete collapse, 15 admit donors within the M31 limit, but only seven do so with $\al\le1$.
This cut on the product does not tell us whether $\alpha\le1$. We need the binding parameter $\lambda$ of each donor.

\subsection{The efficiency of common-envelope ejection}\label{sec:alpha}
How efficiently must orbital energy be used to eject the envelope in each of the 23 binaries?
For each confirmed CE solution, we evaluate $\lambda$ at CE onset and divide the required $\al$ by this value.
We use the BSEEMP fit for $\lambda$ (\texttt{celamf}; cf.\ \cite{DewiTauris2000}; \cite{Claeys2014}). For core-helium-burning and early asymptotic giant branch donors, the fit interpolates between its formula for Hertzsprung-gap stars and that for giants, weighting the latter by the square root of the fraction of the envelope mass in the convective zone.
The fit already includes internal energy other than recombination energy \citep{Marchant2021}.
Its ionisation term can account for none or all of the energy released by recombination. We quote the latter case, which gives the smaller $\alpha$, unless stated otherwise.
For each binary we minimise $\alpha$ separately for delayed explosions and complete collapse over the confirmed solutions on the main wind grid at the adopted metallicity, including all donor stages.
The solution that minimises $\alpha$ need not minimise $\al$.

\subsubsection{All 23 binaries}
With standard winds, only BH4 and BH17 among the 23 binaries admit $\alpha\le1$ under either remnant prescription.
Halving the winds of all binaries raises this number to six under each prescription.
Allowing the wind strength to vary from system to system gives seven under both: BH1, BH4, BH11, BH16, BH17, BH22 and BH23.
Of the remaining 16 systems, eight (BH3, BH5, BH7, BH12, BH15, BH18, BH25 and BH26) require $\alpha>2$ under both prescriptions.
With the ionisation term off, both prescriptions give five binaries with $\alpha_{\min}\le1$ and 16 with $\alpha_{\min}>2$.

For delayed explosions near solar metallicity, these minima rely on the weaker winds that open the red-supergiant branch (subsection~\ref{sec:wind}).
With standard winds and delayed explosions, 13 of the 20 binaries of near-solar metallicity have CE solutions (subsection~\ref{sec:std}).
Eight of these 13 require $\alpha>10$.
The difficulty identified for BH1 and BH2 \citep{ElBadry2023a,ElBadry2023b} thus extends to most of these systems.
In the standard-wind solutions that minimise $\alpha$ for these 13 binaries, the donors enter the CE during core helium burning with envelopes of 26--$39\,\Msun$.
On the red-supergiant branch, the donors that minimise $\alpha$ have only 1.1--$2.3\,\Msun$ of envelope left.
Between the two branches the minimum $\al$ falls by factors of 13--31, but $\lambda$ also decreases, so that the minimum $\alpha$ falls by smaller factors of 6.5--13.
For BH1, lowering $f_{\rm w}$ from 1 to 0.6 reduces $\al$ from 7.19 to 0.30 and $\lambda$ from 1.71 to 0.62.
The required efficiency thus falls from 4.2 to 0.49.

BH4 and BH18, the two binaries of near-solar metallicity outside the red-supergiant sample, mark the extremes.
BH4 has the smallest periastron distance, $13\,R_\odot$, and needs only $\alpha\simeq0.02$ with a red-supergiant donor (0.24 with standard winds).
BH18 has the largest, $1600\,R_\odot$. On the main wind grid its only CE solutions occur at $f_{\rm w}=0.4$, with donors that have not completed core helium burning and retain about $40\,\Msun$ of envelope, and they need $\alpha\ge49$.
At $f_{\rm w}=0.2$, a donor past core helium burning still needs $\alpha\simeq11$ (subsection~\ref{sec:notcovered}).

The three metal-poor binaries require $\alpha>1$ in every CE solution, for both stellar models and both remnant prescriptions.
The minima are 2.2 for BH5, 15 for BH3 and 26 for BH15 in model L, and 2.3, 12 and 18 in model M.
These efficiencies apply only if the binaries interacted. With standard winds, each of the three meets the necessary condition for avoiding Roche-lobe overflow in at least one stellar model (subsection~\ref{sec:res_nonint}).

\subsubsection{The 18 binaries compared with M31}
In all 18 systems the solution of smallest $\alpha$ has a red-supergiant donor under both remnant prescriptions.
Both give the same six systems with $\alpha_{\min}\le1$ and the same 12 with $\alpha_{\min}>1$.
Refining the wind grid locally in steps of 0.01 or less within $0.4\le f_{\rm w}\le1$ leaves all 12 minima above unity.
BH14 reaches 1.02 for complete collapse, while the other 11 remain above 1.1 under both prescriptions.
Just outside this range, BH14 reaches 0.96 at $f_{\rm w}=0.385$ for delayed explosions.
With the ionisation term off, only four systems admit $\alpha\le1$ under either prescription.
On the main wind grid, the median $\alpha_{\min}$ for the 12 systems with $\alpha_{\min}>1$ is 1.70 for delayed explosions and 1.71 for complete collapse.
Four binaries (BH7, BH12, BH25 and BH26) require $\alpha>2$ under both prescriptions.
BH7 has the largest minimum, 4.8 under both.

With no minimum interval between CE onset and collapse, complete collapse raises the number of systems with a donor within the M31 luminosity limit from seven to fifteen.
Of the eight additional systems, only BH1 also admits $\alpha\le1$ in a solution that meets the luminosity limit.
Thus four systems satisfy both conditions in the same solution for delayed explosions and five for complete collapse.
All such BH1 solutions place CE onset and collapse in the same time step. Requiring at least 3~kyr between them leaves three systems per prescription satisfying both conditions.

The absolute efficiencies depend strongly on the assumed binding energies.
In the stellar models of \citet{Sgalletta2026}, the prescription of \citet{Claeys2014} underestimates the binding energies of stars approaching the giant phase by more than an order of magnitude.
For delayed explosions we also estimate $\alpha$ using the binding energies of \citet{Klencki2021} at comparable core masses, taken from their tracks at 0.2, 0.4 and 1.0 times solar metallicity.
For the 12 of these 18 binaries that also have standard-wind solutions, we compare the solution with the smallest $\al$ on each branch.
For the standard-wind donors we interpolate in radius up to $2300\,R_\odot$, using this upper boundary for six of the twelve donors.
For red supergiants we take the lowest binding energy reached after core helium exhaustion across these metallicities.
In each of these 12 binaries the required $\alpha$ falls by a factor of several from the standard-wind to the red-supergiant solution.
With these binding energies the minimum-$\al$ red-supergiant solution in each of the 18 binaries requires $\alpha>1$ for complete envelope ejection.
The reference tracks end with envelopes two to eight times as massive as those of our donors. The binding energies of the thinner envelopes remain uncertain.

A two-stage CE could leave a wide orbit even when ejecting the entire envelope dynamically would require $\alpha>1$.
In the model of Hirai and Mandel (\yearcite{Hirai2022}), the inspiral ejects only the convective envelope with $\alpha=1$.
Stable, non-conservative mass transfer then removes the underlying radiative layer on a thermal timescale.
For low-mass companions this can shrink the orbit, but the effect is small after core helium exhaustion in their $12\,\Msun$ model because little mass remains in that layer.

Across donor radii and companion masses, reproducing their final separations with the classical energy formalism requires effective efficiencies ranging from $\sim0.1$ to above $10^4$ (their section~4).
In the 18-binary red-supergiant sample, 12 systems require $1<\alpha_{\min}\lesssim4.8$ with the BSEEMP fit and the full recombination term.
For CEs that begin after core helium exhaustion, as in our red-supergiant solutions, the effective efficiencies of Hirai and Mandel (\yearcite{Hirai2022}) are about 6--30, above these minima.
The comparison is qualitative because the binding energies differ and their initial orbital energy uses $M_{\rm d}$ where equation~(\ref{eq:ce}) uses $M_{\rm c}$.

Can the second stage finish before core collapse?
In the solutions that minimise $\alpha$ for the 12 binaries with $\alpha_{\min}>1$, CE onset and collapse fall in the same time step for 11 with delayed explosions and all 12 with complete collapse.
Our code treats the CE as instantaneous and cannot resolve the time available for mass transfer in these cases.
If collapse interrupts the transfer, both the pre-collapse mass and the separation used to infer the natal kick may change.

For these 12 binaries we again minimise $\alpha$, requiring at least 3~kyr from CE onset to collapse but imposing no luminosity cut.
All 12 binaries retain red-supergiant solutions with delayed explosions and nine with complete collapse.
For BH7 the minimum $\alpha$ rises from 4.8 to 9.0 in both cases.
To establish whether mass transfer ends in time and leaves a sufficiently wide orbit, we would need to follow the evolution of the radiative layer and the core together.

\subsection{Natal kicks and Galactic motion}
The orbital test requires no red-supergiant solution, so we add BH18 to the 17 binaries in the population test.
In the CE solutions of our main survey, the eccentricities of these 18 binaries change by less than $10^{-4}$ after collapse (subsection~\ref{sec:res_nonint}).
For circular pre-collapse orbits, eight of these 18 wide disc binaries fall outside the VFTS~243 benchmark at the catalogue values ($v_{\rm k}\le10\,\kms$ and $\Delta M\le1\,\Msun$, subsection~\ref{sec:orbreq}).

The key uncertainty is the eccentricity just before collapse.
For 15 of the 18 systems we find no detached solution in the periastron test (subsection~\ref{sec:res_nonint}).
Stable non-conservative mass transfer could have allowed some to avoid a CE \citep{Olejak2025}, and even a CE could have left some eccentricity \citep{Glanz2021}.
A small residual eccentricity can change the conclusion for an individual binary.
For $\Delta M\le1\,\Msun$, BH2 needs a kick of at least $10.4\,\kms$ from a circular orbit. For $e_0=0.05$, a mass decrement of $0.99\,\Msun$ and a prograde kick of $9.5\,\kms$ at periastron produce the observed eccentricity of 0.52.
Even for pre-collapse eccentricities of up to 0.2, however, five systems still exceed the VFTS~243 limits, and BH22 still needs at least $29\,\kms$.

A large eccentricity has two consequences for a CE origin.
At fixed period and masses it allows a smaller separation at collapse [equation~(\ref{eq:kicksep})] and hence more shrinkage during the CE, but it also requires a greater change from a circular orbit at collapse.
At the catalogue values, all five systems that fail the quiet-collapse test even for $e_0\le0.2$ are cluster candidates in \citet{MarinPina2026}.
Because eccentricity is central to that classification, which assumes fallback-scaled kicks, this overlap cannot distinguish dynamical assembly from stronger kicks in isolated binaries.

Do the individual orbits require a spread in kick speeds?
For circular pre-collapse orbits in case~A ($\Delta M=M_{\rm BH}/9$), all 18 allow 42--$94\,\kms$ if the direction and separation at collapse vary between systems.
BH22 sets the lower end and BH13 the upper end. Within this range, the Galactic motions give a 95 per cent upper credible limit of about $60\,\kms$ on the common kick speed in our fiducial disc model (subsection~\ref{sec:orbreq}).
Even fixing both masses and the separation to those of each selected case~B solution, we can reproduce all 18 orbits with $50\,\kms$ kicks by choosing the directions individually.

Would isotropic kicks at this speed reproduce the detected population?
For the 17 systems in the population test (excluding BH18), complete collapse with $50\,\kms$ kicks gives a mean eccentricity of 0.59--0.72 with the original weights and no minimum time interval, above the observed 0.48.
Kicks of $30\,\kms$ can match the mean eccentricity but fall short for BH22 in case~A.
Anisotropic neutrino emission could provide a kick even when no matter escapes \citep{VignaGomez2024}.

An independent search of the DR4 epoch astrometry found six additional candidates, two with $e>0.9$ \citep{Mouzykantskii2026}.
If we overestimate the recovery rate at high eccentricity, correcting it would lower the predicted mean eccentricity and could ease the tension with $50\,\kms$ kicks.

The predicted number of detections favours stronger kicks in the models of \citet{Mapelli2026b}.
Because we condition on 17 detections, our test cannot distinguish kick prescriptions by the total number of detections they predict.

\subsection{Limits of the red-supergiant interpretation}\label{sec:notcovered}
Two of the 20 binaries of near-solar metallicity fall outside our red-supergiant sample, for different reasons.
For BH18, which contains the most massive BH among them, the main wind grid yields no red-supergiant solution and the smallest $\al$ is 78 (subsection~\ref{sec:wind}).
At $f_{\rm w}=0.2$, beyond this grid, we find a donor past core helium burning, but $\al$ is still about 14 and the CE and collapse occur in the same time step.

For the two-day binary BH4, tides have substantially altered the orbit in our solutions.

A CE with a Hertzsprung-gap donor can also reproduce individual BH masses and orbits (subsection~\ref{sec:std}).
The difficulty lies in the population, because this path would add light BHs, whereas none of the 17 binaries of subsection~\ref{sec:res_pop} has a measured BH mass below $6.03\,\Msun$.
For delayed explosions without kicks we now include donors of both kinds, keeping the total at 17 detections.
With $\al=10$ at all three metallicities we expect 4.5--9.7 measured masses below this threshold from the Hertzsprung-gap path alone, depending on the winds.
The maximum probability of finding no such system is 0.005 (0.046 for $f_{\rm M}>3\,\Msun$), which is an upper bound on the probability of finding no light BH at all.
At $\al=1$ or 3 some wind choices give on average fewer than one light BH from the Hertzsprung-gap path.
If all binaries with such donors merge, as in the original code, the calculation in subsection~\ref{sec:res_pop} applies unchanged.

Some of the binaries may instead have formed in star clusters.
Binaries can escape from low-mass clusters within a Gyr \citep{MarinPina2026a}, so Galactic motion alone cannot establish an isolated origin.
Tanikawa and Tokuno (\yearcite{Tanikawa2026}) report a candidate tertiary around BH7.
If bound, it would favour a dynamical or triple origin.
BH7 is also the only binary in our red-supergiant sample that requires a donor above $\log(L/L_\odot)=5.70$ for both delayed explosions and complete collapse.
With halved winds and complete collapse, however, BH7 can form without Roche-lobe overflow (subsection~\ref{sec:res_nonint}), so the luminosity constraint alone cannot establish a cluster origin.

\section{Conclusions}\label{sec:conclusions}
We searched for common-envelope (CE) histories that reproduce the BH masses, periods and eccentricities of 23 dormant BH binaries in \textit{Gaia} DR4.
With weaker winds, less massive stars can form BHs of the observed masses and engulf their companions as red supergiants after core helium burning, when little envelope remains.

\begin{enumerate}
\item With standard winds and delayed explosions, the interacting binaries in our initial search leave BHs too light for seven of the 20 binaries of near-solar metallicity, and eight others require $\al=24$--52.
Choosing weaker winds for each system permits later interaction and lowers these eight minima to 0.8--3.3.
All but BH18 among the 20 admit red-supergiant donors.
For both delayed explosions and complete collapse, only the two shortest-period binaries in our sample of 23 admit $\alpha\le1$ with standard winds. Six do so if all winds are halved, and seven with individually chosen winds. These counts include internal energy and the full recombination term.

\item Complete collapse allows fainter red supergiants to produce BHs of the same mass.
Of the 20 binaries of near-solar metallicity, BH18 has no red-supergiant solution on the main wind grid and BH4 undergoes substantial tidal evolution in our models.
For the remaining 18 we use the brightest confirmed red supergiant in M31 as a reference, $\log(L/L_\odot)=5.53$.
With no minimum interval between CE onset and collapse, seven systems admit donors within this limit for delayed explosions and fifteen for complete collapse.
Requiring $\alpha\le1$ in the same solution leaves only four and five, respectively.
If at least 3~kyr must elapse, seven and eight systems meet the luminosity limit without a cut on $\alpha$.
With the BSEEMP fit for $\lambda$ and the full recombination term, the same 12 of the 18 systems require $\alpha>1$ under both prescriptions even without a luminosity or time cut, although BH14 lies close to unity.
The inferred efficiencies depend on the uncertain binding energies of these thin envelopes.

\item Of these 18 binaries, 17 have periods above 100~d. None of the 17 has a measured BH mass below $6.03\,\Msun$.
With delayed explosions, no kicks and no minimum interval from CE onset to collapse, we expect 5.8--16.8 such measurements per 17 detections before downweighting luminous donors.
Kicks can preferentially disrupt binaries containing light BHs.
With these original weights, every delayed model giving more than a 5 per cent chance of measuring no light BHs predicts more than eleven donors above the M31 limit on average.
Complete collapse can account for the absence of light BHs with far fewer luminous donors.
For circular orbits before complete collapse, however, mass loss alone gives $e\simeq0.10$, well below the observed mean of 0.48.
Isotropic kicks of $30\,\kms$ can bring the predicted mean close to the observed value.

\item Matching the mean eccentricity does not ensure that a model reproduces every orbit.
For the orbital test we add BH18 to these 17 systems, giving 18 wide disc binaries. This test does not require a red-supergiant solution.
For 15 of the 18, no detached solution survives our test with standard or halved winds under any of the three remnant prescriptions. Interaction need not imply a CE.
For circular pre-collapse orbits, eight of the 18 lie outside the quiet-collapse benchmark based on VFTS~243 (kick $\le10\,\kms$ and mass decrement $\le1\,\Msun$).
Allowing pre-collapse eccentricities up to 0.2 reduces this number to five.
For circular pre-collapse orbits in case~A, where only neutrino emission reduces the gravitating mass, BH22 requires a kick of at least $42\,\kms$.
All 18 orbits admit a common kick speed in the range 42--$94\,\kms$ if the direction and separation at collapse can vary between systems.

\item For the 24 systems other than BH3 and BH15 we find no significant excess in the mean rank of transverse peculiar speeds relative to nearby stars.
For the 18 wide disc binaries, our fiducial disc model gives a 95 per cent upper credible limit of $45\,\kms$ on a common recoil speed from Galactic motions alone.
For a common natal kick speed with a uniform prior over the 42--$94\,\kms$ allowed by the orbits in case~A, the corresponding limit is about $60\,\kms$.
\end{enumerate}

Complete collapse can ease the tension between BH masses and red-supergiant luminosities if collapse follows soon after CE onset.
Whether the companion can eject the envelope with the energy and time available remains uncertain.
If the CE left circular orbits, the collapses that followed cannot all have been quiet.

\section*{Funding}
This work was supported by the Japan Society for the Promotion of Science (JSPS) Grant-in-Aid for Transformative Research Areas (A), grant number JP23H04893, by the Japan Science and Technology Agency (JST) FOREST Program, grant number JPMJFR265T, and by the Science Moves Award.

\begin{ack}
The author is deeply grateful to Kenta Hotokezaka and Kohei Inayoshi for their great encouragement.
This work has made use of data from the European Space Agency (ESA) mission \textit{Gaia} (https://www.cosmos.esa.int/gaia), processed by the \textit{Gaia} Data Processing and Analysis Consortium (DPAC, https://www.cosmos.esa.int/web/gaia/dpac/consortium). Funding for the DPAC has been provided by national institutions, in particular the institutions participating in the \textit{Gaia} Multilateral Agreement.
In preparing this work the author used generative AI systems (Claude Fable 5.2, Claude Opus 5.5 and Claude Opus 5.6, Anthropic) to write and run analysis and driver codes for the binary-evolution calculations,
to process the resulting data, to search the literature, and to draft and revise parts of the text, and another system (ChatGPT 6.2 Astra, OpenAI) to review drafts, cross-check numerical results and suggest revisions to the text before submission.
The author checked the codes, the results and the text, and takes full responsibility for the content of this paper.
\end{ack}

\section*{Data availability}
The \textit{Gaia} DR4 data used in this article \citep{GaiaDR4} were retrieved from the ESA \textit{Gaia} archive (https://gea.esac.esa.int/archive/): the tables gaia\_source, bh\_two\_body\_orbit, all\_source\_rvs and ap\_xp, and the epoch radial velocities of rvs\_epoch\_parameters\_single through DataLink. The same tables carry dataset DOIs at Gaia@AIP, cited here as European Space Agency and DPAC Consortium (\yearcite{GaiaTabSource}, \yearcite{GaiaTabBH}, \yearcite{GaiaTabASR}, \yearcite{GaiaTabAP}, \yearcite{GaiaTabRVS}). The ground-based radial velocities used here (BH12, BH15, BH16, BH18 and BH22) are listed in table~D.1 of \citet{Mazeh2026}. The metallicity of BH15 is taken from the public table of Andrae, Rix, and Chandra (\yearcite{AndraeTable}). The stellar tracks of \citet{Klencki2021}, version DATA\_v2, are available at https://ftp.science.ru.nl/astro/jklencki/. The other data underlying this article, among them machine-readable versions of tables~\ref{tab:appsol}--\ref{tab:appkick}, and the scripts that produce them will be shared on reasonable request to the author.

\appendix
\section{Formation solutions, metallicities and kick inputs}\label{sec:apptables}
Table~\ref{tab:appsol} gives the CE solutions for the 23 binaries with measured metallicities.
Tables~\ref{tab:appaltz} and \ref{tab:appkick} each cover 21 of these binaries.
We omit BH14 and BH17 from the metallicity comparison (table~\ref{tab:appaltz}) because they lack a second estimate, and BH4 and BH17 from the kick limits (table~\ref{tab:appkick}) because tides may have altered their orbits.

We check the catalogue metallicities of BH1--BH3 against high-resolution spectroscopy.
For BH1 we use [Fe/H] $=-0.20$ as a proxy for [M/H] \citep{ElBadry2023a}.
For BH2, [Fe/H] $=-0.22$ and [$\alpha$/Fe] $=+0.26$ \citep{ElBadry2023b} give [M/H] $\simeq-0.04$ with the relation of Salaris, Chieffi, and Straniero (\yearcite{Salaris1993}).
For BH3, \citet{Panuzzo2024} report [M/H] $=-2.21$.
Subtracting these estimates from the catalogue values gives $+0.08$, $-0.10$ and $+0.34$~dex, respectively.

The DR4 archive lists XP metallicities of $+0.14$ for both BH2 and BH15 \citep{Creevey2026}.
For BH2 we adopt the catalogue value of $-0.14$, which agrees with the RVS estimate.
For BH15 we use $-1.22$ from the DR3 XP analysis of Andrae, Rix, and Chandra (\yearcite{AndraeTable}) (subsection~\ref{sec:sample}).

\begin{table*}
  \tbl{CE solutions with the smallest confirmed $\al$ for each binary and stellar model, at the adopted metallicity (delayed supernova model).\footnotemark[$*$] }{%
  \setlength{\tabcolsep}{5.25pt}\begin{tabular}{lcrrrlrrrrrrrrr}
      \hline
      System & $f_{\rm w}$ & $M_{\rm ZAMS}$ & $P_0$ & $\al$ & Donor & $t_{\rm CE}$ & $\Delta t$ & $M_{\rm pre}$ & $a_{\rm pre}$ & $M_{\rm BH}$ & $M_2$ & $v_{\rm k}$ & $P$ & $e$\\
       & & ($\Msun$) & (d) & & & (Myr) & (kyr) & ($\Msun$) & ($R_\odot$) & ($\Msun$) & ($\Msun$) & ($\kms$) & (d) & \\
      \hline
BH1 & 1 & 90.2 & 1171 & 7.19 & CHeB & 3.618 & 480 & 12.15 & 169.2 & 8.82 & 0.93 & 14 & 185.3 & 0.432\\
BH1 & 0.6 & 31.9 & 1653 & 0.298 & RSG & 6.444 & 0 & 12.35 & 169.7 & 8.90 & 0.95 & 14 & 185.5 & 0.432\\
      \noalign{\vskip 2pt}
BH2 & 1 & 87.0 & 1240 & 23.6 & CHeB & 3.652 & 480 & 12.36 & 526.3 & 9.15 & 0.97 & 9 & 1276 & 0.517\\
BH2 & 0.6 & 32.1 & 1727 & 1.36 & RSG & 6.426 & 0 & 12.49 & 525.8 & 9.13 & 0.99 & 9 & 1277 & 0.517\\
      \noalign{\vskip 2pt}
BH3 (L) & 0.7 & 69.2 & 654 & 1.61 & CHeB & 3.209 & 0.00024 & 34.42 & 944.9 & 30.98 & 0.81 & 23 & 4397 & 0.739\\
BH3 (M) & 1 & 77.8 & 1426 & 4.01 & CHeB & 2.941 & 52 & 35.54 & 957.0 & 31.98 & 0.81 & 24 & 4397 & 0.739\\
BH3 (M) & 0.8 & 73.3 & 2173 & 3.7 & CHeB & 3.067 & 3.2 & 33.55 & 939.3 & 30.20 & 0.81 & 24 & 4397 & 0.739\\
      \noalign{\vskip 2pt}
BH4 & 1 & 76.8 & 1437 & 0.416 & CHeB & 3.782 & 490 & 12.32 & 10.3 & 9.07 & 1.13 & 133 & 1.876 & 0.027\\
BH4 & 0.65 & 31.9 & 1558 & 0.0144 & RSG & 6.497 & 0 & 12.38 & 8.7 & 8.95 & 1.15 & 149 & 1.899 & 0.022\\
      \noalign{\vskip 2pt}
BH5 (L) & 1 & 40.1 & 593 & 0.416 & CHeB & 4.522 & 4.2 & 17.76 & 255.8 & 15.98 & 0.72 & 36 & 1173 & 0.790\\
BH5 (L) & 0.9 & 43.4 & 665 & 0.365 & CHeB & 4.276 & 0.049 & 19.54 & 263.8 & 17.59 & 0.71 & 37 & 1173 & 0.790\\
BH5 (M) & 1 & 40.5 & 394 & 0.285 & YSG & 4.397 & 0 & 15.96 & 247.2 & 14.37 & 0.72 & 35 & 1174 & 0.790\\
      \noalign{\vskip 2pt}
BH7 & 1 & 158.1 & 633 & 52.4 & CHeB & 3.307 & 410 & 16.09 & 1290.6 & 14.48 & 1.11 & 4 & 1820 & 0.190\\
BH7 & 0.55 & 36.8 & 1784 & 3.33 & RSG & 5.916 & 0 & 14.84 & 1256.1 & 13.36 & 1.13 & 4 & 1822 & 0.190\\
      \noalign{\vskip 2pt}
BH8 & 0.45 & 34.8 & 2199 & 1.92 & RSG & 5.903 & 0 & 13.85 & 779.6 & 11.55 & 1.34 & 10 & 1829 & 0.480\\
      \noalign{\vskip 2pt}
BH9 & 1 & 74.2 & 1808 & 24.9 & CHeB & 3.846 & 440 & 15.12 & 456.0 & 13.61 & 0.92 & 21 & 1333 & 0.640\\
BH9 & 0.75 & 31.0 & 1759 & 0.842 & RSG & 6.854 & 0 & 12.03 & 393.2 & 8.39 & 0.94 & 12 & 1334 & 0.640\\
      \noalign{\vskip 2pt}
BH11 & 0.4 & 30.6 & 2402 & 0.0863 & RSG & 6.207 & 0.71 & 11.89 & 91.5 & 8.19 & 0.96 & 25 & 164 & 0.660\\
      \noalign{\vskip 2pt}
BH12 & 1 & 110.6 & 996 & 27.7 & CHeB & 3.469 & 460 & 12.73 & 804.4 & 9.78 & 1.15 & 7 & 1790 & 0.426\\
BH12 & 0.55 & 32.9 & 1896 & 2.15 & RSG & 6.266 & 0 & 12.88 & 803.8 & 9.80 & 1.18 & 6 & 1791 & 0.426\\
      \noalign{\vskip 2pt}
BH13 & 1 & 83.3 & 1265 & 25.5 & CHeB & 3.687 & 510 & 11.31 & 789.5 & 7.55 & 1.42 & 6 & 1147 & 0.190\\
BH13 & 0.8 & 26.0 & 1706 & 0.931 & RSG & 7.650 & 0 & 9.54 & 708.8 & 5.05 & 1.48 & 10 & 1148 & 0.190\\
      \noalign{\vskip 2pt}
BH14 & 0.4 & 32.4 & 2527 & 0.444 & RSG & 5.869 & 6.2 & 12.40 & 870.6 & 9.06 & 2.12 & 5 & 1237 & 0.210\\
      \noalign{\vskip 2pt}
BH15 (L) & 1 & 101.9 & 663 & 612 & CHeB & 2.504 & 270 & 43.44 & 1402.0 & 39.09 & 0.80 & 13 & 2619 & 0.490\\
BH15 (L) & 0.8 & 85.1 & 927 & 3.43 & RSG & 2.977 & 0 & 42.67 & 1402.0 & 38.40 & 0.80 & 14 & 2621 & 0.490\\
BH15 (M) & 1 & 94.4 & 5087 & 6.33 & CHeB & 2.716 & 91 & 40.59 & 1383.6 & 36.53 & 0.80 & 14 & 2619 & 0.490\\
BH15 (M) & 0.8 & 88.7 & 5730 & 5.78 & CHeB & 2.835 & 32 & 39.92 & 1375.6 & 35.93 & 0.80 & 14 & 2619 & 0.490\\
      \noalign{\vskip 2pt}
BH16 & 1 & 158.8 & 522 & 2.64 & CHeB & 3.311 & 490 & 11.19 & 82.6 & 7.42 & 0.91 & 34 & 925 & 0.900\\
BH16 & 0.55 & 29.1 & 1941 & 0.112 & RSG & 6.735 & 0 & 11.07 & 81.2 & 6.97 & 0.93 & 31 & 925.8 & 0.900\\
      \noalign{\vskip 2pt}
BH17 & 1 & 156.0 & 610 & 0.998 & CHeB & 3.317 & 490 & 11.35 & 70.0 & 7.65 & 2.18 & 28 & 21.65 & 0.002\\
BH17 & 0.6 & 28.6 & 2153 & 0.0369 & RSG & 6.853 & 0 & 10.81 & 67.7 & 6.61 & 2.30 & 34 & 21.68 & 0.002\\
      \noalign{\vskip 2pt}
BH18 & 0.4 & 144.5 & 1015 & 77.8 & CHeB & 3.249 & 370 & 19.78 & 1640.1 & 17.81 & 1.01 & 2 & 1901 & 0.060\\
      \noalign{\vskip 2pt}
BH19 & 0.45 & 29.8 & 2012 & 0.792 & RSG & 6.267 & 0.88 & 11.18 & 598.8 & 7.13 & 0.88 & 11 & 621.6 & 0.040\\
      \noalign{\vskip 2pt}
BH20 & 1 & 50.6 & 1588 & 36.2 & CHeB & 4.518 & 530 & 12.03 & 358.7 & 8.52 & 0.71 & 9 & 585.5 & 0.430\\
BH20 & 0.95 & 29.5 & 1357 & 1.17 & RSG & 7.201 & 0 & 11.27 & 341.5 & 7.25 & 0.72 & 9 & 586 & 0.430\\
      \noalign{\vskip 2pt}
BH22 & 0.5 & 34.3 & 1722 & 0.0977 & RSG & 6.016 & 0 & 13.59 & 63.1 & 11.06 & 0.95 & 49 & 104.3 & 0.710\\
      \noalign{\vskip 2pt}
BH23 & 1 & 195.5 & 349 & 6.55 & CHeB & 3.261 & 510 & 10.25 & 204.8 & 6.18 & 0.83 & 16 & 2143 & 0.850\\
BH23 & 0.55 & 27.1 & 1904 & 0.281 & RSG & 7.045 & 0 & 10.12 & 200.3 & 5.72 & 0.85 & 15 & 2145 & 0.850\\
      \noalign{\vskip 2pt}
BH24 & 1 & 59.9 & 1840 & 25.3 & CHeB & 4.164 & 490 & 13.20 & 381.2 & 10.51 & 0.86 & 20 & 2116 & 0.760\\
BH24 & 0.75 & 31.0 & 1731 & 0.807 & RSG & 6.853 & 0 & 12.03 & 356.0 & 8.39 & 0.88 & 15 & 2118 & 0.760\\
      \noalign{\vskip 2pt}
BH25 & 1 & 86.4 & 1181 & 36.3 & CHeB & 3.654 & 500 & 11.62 & 754.9 & 8.01 & 0.92 & 5 & 1396 & 0.320\\
BH25 & 0.65 & 29.7 & 1640 & 1.56 & RSG & 6.791 & 0 & 11.32 & 734.2 & 7.32 & 0.94 & 6 & 1398 & 0.320\\
      \noalign{\vskip 2pt}
BH26 & 0.4 & 30.4 & 2350 & 1.25 & RSG & 6.186 & 0.33 & 11.79 & 921.8 & 8.01 & 0.85 & 5 & 1983 & 0.340\\
      \hline
    \end{tabular}}\label{tab:appsol}
\begin{tabnote}
\footnotemark[$*$] For each binary and stellar model we list the minimum over the sampled wind factors and, where available, the minimum for standard winds ($f_{\rm w}=1$). The two coincide for BH5 in model M, so we list that solution once.
(L) and (M) mark the two stellar models for the metal-poor BH3, BH5 and BH15 (subsection~\ref{sec:code}).
BH3 has a standard-wind solution only in model M.\\
$M_{\rm ZAMS}$ and $P_0$ are the initial primary mass and period. The companion starts at its observed mass.
At CE onset the donor is burning helium in its core (CHeB) or has completed core helium burning. In the latter case we distinguish red (RSG, $T_{\rm eff}<4500$~K) and yellow (YSG, $T_{\rm eff}\ge4500$~K) supergiants.
$t_{\rm CE}$ is the age at CE onset (the start of Roche-lobe overflow) and $\Delta t$ is the time from then to collapse.
A zero means that the code treats both events in the same time step. We assume that the envelope is ejected first (subsection~\ref{sec:code}).\\
$M_{\rm pre}$ and $a_{\rm pre}$ are the primary mass and separation just before collapse.
$M_{\rm BH}$ and $M_2$ are the BH and companion masses at BH formation.
$v_{\rm k}$ is the kick applied in this solution.
$P$ and $e$ refer to the comparison epoch (subsection~\ref{sec:search}).
For BH4 we use the extended search and compare the orbits 100 and 130~Myr after collapse for $f_{\rm w}=1$ and 0.65, respectively.
For BH17 we retain the standard search.
\end{tabnote}
\end{table*}

\begin{table*}
  \tbl{Minimum confirmed $\al$ and donor stage on two metallicity scales at fixed wind strength (delayed supernova model).\footnotemark[$*$] }{%
  \setlength{\tabcolsep}{7pt}\begin{tabular}{lrrllcccccc}
      \hline
       & \multicolumn{2}{c}{[M/H]} & \multicolumn{2}{c}{$Z$} & \multicolumn{2}{c}{$\al$ ($f_{\rm w}=1$)} & \multicolumn{2}{c}{$\al$ ($f_{\rm w}=0.7$)} & \multicolumn{2}{c}{$\al$ ($f_{\rm w}=0.5$)}\\
      \cline{2-3}\cline{4-5}\cline{6-7}\cline{8-9}\cline{10-11}
      System & adopted & altern. & adopted & altern. & adopted & altern. & adopted & altern. & adopted & altern.\\
      \hline
BH1 & $-0.12$ & $-0.14$ & 0.0152 & 0.0145 & 7.2 C & 7.5 H & 10 C & 10 C & 1.3 R & 1.5 R\\
BH2 & $-0.14$ & $-0.23$ & 0.0145 & 0.0118 & 24 C & 29 C & 34 C & 38 C & 4.6 R & 6.1 R\\
BH3 (L) & $-1.87$ & $-1.82$ & $2.7\times10^{-4}$ & $3.0\times10^{-4}$ & -- & -- & 1.6 C & 1.6 R & 17 R & 17 R\\
BH3 (M) & $-1.87$ & $-1.82$ & $2.7\times10^{-4}$ & $3.0\times10^{-4}$ & 4.0 C & 4.0 C & \ldots & \ldots & \ldots & \ldots\\
BH4 & $-0.17$ & $-0.33$ & 0.0135 & 0.0094 & 0.42 C & 0.44 C & \ldots & \ldots & \ldots & \ldots\\
BH5 (L) & $-1.26$ & $-0.42$ & $1.1\times10^{-3}$ & 0.0076 & 0.42 C & 18 C & \ldots & \ldots & \ldots & \ldots\\
BH7 & $-0.26$ & $-0.67$ & 0.0110 & 0.0043 & 52 C & 2.9 R & 72 C & 3.5 R & 3.4 R & 4.5 R\\
BH8 & $-0.03$ & $+0.07$ & 0.0187 & 0.0235 & -- & -- & 26 C & -- & 36 C & 27 C\\
BH9 & $-0.35$ & $-0.52$ & 0.0089 & 0.0060 & 25 C & 1.4 R & 0.87 R & 7.1 R & 2.7 R & 15 R\\
BH11 & $+0.13$ & $-0.12$ & 0.0270 & 0.0152 & -- & 3.9 C & 2.8 C & 0.15 R & 4.0 C & 0.72 R\\
BH12 & $-0.11$ & $-0.16$ & 0.0155 & 0.0138 & 28 C & 32 C & 43 H & 47 C & 4.8 R & 6.1 R\\
BH13 & $-0.09$ & $-0.29$ & 0.0163 & 0.0103 & 26 C & 1.1 R & 0.98 R & 3.6 R & 6.1 R & 10 R\\
BH15 (L) & $-1.22$ & $-1.22$ & $1.2\times10^{-3}$ & $1.2\times10^{-3}$ & 612 C & 612 C & 9.1 R & 9.1 R & 37 R & 37 R\\
BH15 (M) & $-1.22$ & $-1.22$ & $1.2\times10^{-3}$ & $1.2\times10^{-3}$ & 6.3 C & 6.3 C & \ldots & \ldots & \ldots & \ldots\\
BH16 & $+0.00$ & $-0.30$ & 0.0200 & 0.0100 & 2.6 C & 5.1 C & 4.0 C & 0.21 R & 0.12 R & 1.1 R\\
BH18 & $+0.03$ & $-0.11$ & 0.0214 & 0.0155 & -- & -- & -- & -- & -- & 96 C\\
BH19 & $+0.32$ & $-0.13$ & 0.0300 & 0.0148 & -- & 35 C & 23 C & 1.3 R & 0.81 R & 8.5 R\\
BH20 & $-0.39$ & $-0.39$ & 0.0081 & 0.0081 & 36 C & 36 C & \ldots & \ldots & \ldots & \ldots\\
BH22 & $-0.07$ & $-0.16$ & 0.0170 & 0.0138 & -- & 2.5 C & 2.8 C & 3.3 C & 0.10 R & 0.15 R\\
BH23 & $+0.06$ & $-0.10$ & 0.0230 & 0.0159 & 6.6 C & 9.9 C & 9.2 C & 0.41 R & 0.29 R & 1.6 R\\
BH24 & $-0.35$ & $-0.42$ & 0.0089 & 0.0076 & 25 C & 33 C & 0.85 R & 3.4 R & 4.8 R & 8.4 R\\
BH25 & $-0.10$ & $-0.47$ & 0.0159 & 0.0068 & 36 C & 6.8 R & 54 C & 21 R & 8.5 R & 35 R\\
BH26 & $+0.16$ & $-0.06$ & 0.0289 & 0.0174 & -- & 41 C & -- & 67 C & 53 C & 7.3 R\\
      \hline
    \end{tabular}}\label{tab:appaltz}
\begin{tabnote}
\footnotemark[$*$] The adopted [M/H] values come from \citet{Mazeh2026}, except for BH15 (subsection~\ref{sec:sample}).
The alternative values come from the XP analysis of Andrae, Rix, and Chandra (\yearcite{Andrae2023}) as tabulated by Gholamhoseinian and Wadekar (\yearcite{Gholamhoseinian2026}).
All 21 agree with version V2.1 of the public table \citep{AndraeTable} at the precision shown.
We use $Z=\min(0.03,0.02\times10^{[\mathrm{M/H}]})$.
The two scales give the same [M/H] for BH15 and BH20.
In subsection~\ref{sec:wind} we compare the 17 binaries with different [M/H] values and paired results at all three wind factors.\\
H, C and R denote the Hertzsprung gap, core helium burning and the early asymptotic giant branch, respectively. Here R specifies the evolutionary stage (BSE type 5) without a separate temperature cut.
A dash means that the search found no confirmed CE solution. Ellipses mark omitted comparisons. For BH4, BH5 and BH20 and for both rows of model M, we compare only the standard winds. BH4 uses the extended search.\\
(L) and (M) mark the two stellar models for metal-poor stars ($Z\le2\times10^{-3}$; subsection~\ref{sec:code}). For BH15, using the catalogue [M/H] of $-1.29$ ($Z=0.00103$) gives no confirmed solution in model L and a minimum $\al=6.3$ (C) in model M with standard winds.
For BH18 at $f_{\rm w}=0.4$ the minima are 78 (C) and 117 (C) on the adopted and alternative scales, respectively.
\end{tabnote}
\end{table*}

\begin{table*}
  \tbl{Natal kicks and centre-of-mass recoils allowed by the 21 long-period orbits in table~\ref{tab:kick}.\footnotemark[$*$] }{%
  \setlength{\tabcolsep}{2.6pt}
  \begin{tabular}{lrrrrrrrccrrrrrrrrrc}
      \hline
       & \multicolumn{3}{c}{Catalogue} & \multicolumn{5}{c}{Case A} & \multicolumn{11}{c}{Case B}\\
      \cline{2-4}\cline{5-9}\cline{10-20}
      System & $e$ & $M_{\rm BH}$ & $M_2$ & $a_{\rm A}$ & $M_{\rm pre}$ & $v_{\rm k,min}$ & $v_{\rm k,max}$ & $V_{\rm sys}^{\rm orb}$ & $f_{\rm w}$ & $\al$ & $M_{\rm pre}$ & $M_{\rm BH}$ & $M_2$ & $\Delta M$ & $a_{\rm B}$ & $a_{\rm pre}$ & $v_{\rm k,min}$ & $v_{\rm k,max}$ & $V_{\rm sys}^{\rm orb}$\\
      \hline
BH1 & 0.43 & 8.69 & 0.93 & 291 & 9.66 & 15.6 & 237 & 13.1--215 & 1 & 7.2 & 12.15 & 8.82 & 0.93 & 3.33 & 292 & 169 & 4.1 & 249 & 0.7--228\\
BH2 & 0.52 & 8.89 & 0.97 & 1062 & 9.88 & 11.1 & 138 & 9.4--125 & 1 & 24 & 12.36 & 9.15 & 0.97 & 3.21 & 1071 & 526 & 5.1 & 145 & 3.0--133\\
BH3 & 0.74 & 31.11 & 0.81 & 3584 & 34.57 & 16.9 & 191 & 16.6--187 & 1 & 4.0 & 35.54 & 31.98 & 0.81 & 3.55 & 3617 & 957 & 17.1 & 193 & 16.7--189\\
BH5 & 0.79 & 12.84 & 0.71 & 1117 & 14.27 & 21.3 & 251 & 20.4--238 & 1 & 0.29 & 15.96 & 14.37 & 0.72 & 1.60 & 1157 & 247 & 22.1 & 260 & 21.2--248\\
BH7 & 0.19 & 14.30 & 1.11 & 1562 & 15.89 & 2.0 & 103 & 1.5--96 & 1 & 52 & 16.09 & 14.48 & 1.11 & 1.61 & 1568 & 1291 & 2.0 & 104 & 1.5--97\\
BH8 & 0.48 & 11.01 & 1.31 & 1453 & 12.23 & 9.4 & 126 & 7.8--113 & 0.45 & 1.9 & 13.85 & 11.55 & 1.34 & 2.29 & 1475 & 780 & 7.4 & 130 & 5.7--118\\
BH9 & 0.64 & 10.23 & 0.92 & 1139 & 11.37 & 15.2 & 168 & 14.2--155 & 1 & 25 & 15.12 & 13.61 & 0.92 & 1.51 & 1244 & 456 & 16.6 & 183 & 15.8--172\\
BH11 & 0.66 & 7.87 & 0.94 & 261 & 8.74 & 29.0 & 322 & 26.5--289 & 0.4 & 0.09 & 11.89 & 8.19 & 0.96 & 3.71 & 264 & 91 & 14.3 & 345 & 7.8--314\\
BH12 & 0.43 & 9.40 & 1.15 & 1361 & 10.44 & 7.4 & 114 & 6.1--102 & 1 & 28 & 12.73 & 9.78 & 1.15 & 2.95 & 1377 & 804 & 3.5 & 119 & 1.8--108\\
BH13 & 0.19 & 6.03 & 1.42 & 901 & 6.70 & 2.1 & 94 & 0.9--77 & 1 & 26 & 11.31 & 7.55 & 1.42 & 3.76 & 958 & 790 & 4.7 & 107 & 6.6--93\\
BH14 & 0.21 & 9.74 & 2.03 & 1103 & 10.82 & 2.8 & 109 & 1.5--91 & 0.4 & 0.44 & 12.40 & 9.06 & 2.12 & 3.34 & 1084 & 871 & 2.0 & 112 & 4.1--93\\
BH15 & 0.49 & 37.40 & 0.80 & 2694 & 41.56 & 12.2 & 166 & 11.8--162 & 1 & 6.3 & 40.59 & 36.53 & 0.80 & 4.06 & 2674 & 1384 & 12.1 & 164 & 11.7--161\\
BH16 & 0.90 & 7.59 & 0.91 & 816 & 8.43 & 23.7 & 342 & 21.5--307 & 1 & 2.6 & 11.19 & 7.42 & 0.91 & 3.77 & 810 & 83 & 24.3 & 362 & 15.9--328\\
BH18 & 0.06 & 17.23 & 1.01 & 1701 & 19.14 & 1.0 & 97 & 1.2--92 & 0.4 & 78 & 19.78 & 17.81 & 1.01 & 1.98 & 1718 & 1640 & 1.0 & 98 & 1.2--93\\
BH19 & 0.04 & 7.05 & 0.86 & 611 & 7.83 & 1.4 & 105 & 1.8--94 & 0.45 & 0.79 & 11.18 & 7.13 & 0.88 & 4.05 & 613 & 599 & 10.6 & 114 & 11.7--104\\
BH20 & 0.43 & 7.82 & 0.71 & 602 & 8.69 & 10.1 & 155 & 8.7--142 & 1 & 36 & 12.03 & 8.52 & 0.71 & 3.50 & 618 & 359 & 1.5 & 168 & 0.4--156\\
BH22 & 0.71 & 12.14 & 0.93 & 220 & 13.49 & 41.7 & 466 & 39.3--435 & 0.5 & 0.10 & 13.59 & 11.06 & 0.95 & 2.52 & 213 & 63 & 39.9 & 463 & 33.9--429\\
BH23 & 0.85 & 7.49 & 0.83 & 1418 & 8.32 & 16.3 & 208 & 14.9--188 & 1 & 6.6 & 10.25 & 6.18 & 0.83 & 4.07 & 1339 & 205 & 8.4 & 213 & 3.0--193\\
BH24 & 0.76 & 9.16 & 0.86 & 1496 & 10.18 & 15.1 & 173 & 14.0--159 & 1 & 25 & 13.20 & 10.51 & 0.86 & 2.69 & 1560 & 381 & 16.3 & 186 & 13.9--173\\
BH25 & 0.32 & 7.37 & 0.92 & 1064 & 8.19 & 4.7 & 103 & 3.7--92 & 1 & 36 & 11.62 & 8.01 & 0.92 & 3.61 & 1091 & 755 & 1.7 & 112 & 3.2--102\\
BH26 & 0.34 & 8.13 & 0.83 & 1380 & 9.03 & 4.7 & 96 & 3.9--87 & 0.4 & 1.2 & 11.79 & 8.01 & 0.85 & 3.77 & 1375 & 922 & 1.6 & 101 & 2.9--93\\
      \hline
    \end{tabular}}\label{tab:appkick}
\begin{tabnote}
\footnotemark[$*$] Masses, lengths and speeds are in $\Msun$, $R_\odot$ and $\kms$, respectively.
We compute the post-collapse semi-major axes $a_{\rm A}$ and $a_{\rm B}$ from the observed period and the post-collapse masses of each case.
Case A uses the catalogue masses with $M_{\rm pre}=M_{\rm BH}/0.9$ (neutrino losses only).
Case B takes the masses from the solution with the smallest $\al$ across stellar models in table~\ref{tab:appsol} (model M for BH3, BH5 and BH15), using standard winds where possible and otherwise minimising over $f_{\rm w}$.
$\Delta M=M_{\rm pre}-M_{\rm BH}$ includes the mass equivalent of the energy carried away by neutrinos.\\
The listed $a_{\rm pre}$ belongs to the selected solution.
To obtain the kick limits and the range of recoil speeds $V_{\rm sys}^{\rm orb}$ we vary the radius of the circular pre-collapse orbit from $a(1-e)$ to $a(1+e)$ using the appropriate $a$ for each case (subsection~\ref{sec:kick}).
For BH22 the solution in table~\ref{tab:appsol} uses a kick of $48.7\,\kms$ at $a_{\rm pre}=63.1\,R_\odot$. Over the full range of separations at the same masses the minimum kick is $39.9\,\kms$.
\end{tabnote}
\end{table*}

\end{document}